\documentclass[10pt,journal,twoside]{IEEEtran}
\usepackage{xcolor}
\usepackage{graphicx}
\usepackage{amsmath,amssymb, amsthm}
\usepackage{upgreek}
\newlength{\dhatheight}

\usepackage{mathtools}
\usepackage{bm}
\usepackage{yhmath}
\usepackage{mathrsfs}
\newcommand{\R}{\mathbb R}
\newcommand{\X}{\mathcal X}

\newtheorem{theorem}{Theorem}[section]
\newtheorem{definition}[theorem]{Definition}
\newtheorem{assumption}[theorem]{Assumption}
\newtheorem{lemma}[theorem]{Lemma}

\newtheorem{remark}[theorem]{Remark}

\newtheorem{corollary}[theorem]{Corollary}
\newtheorem{proposition}[theorem]{Proposition}
\newtheorem{problem}{Problem}

\newcommand{\longthmtitle}[1]{\mbox{}{\textit{(#1):}}}

\usepackage{apptools}
\AtAppendix{\counterwithin{theorem}{section}}

\usepackage{algorithmic}
\usepackage{enumerate}

\usepackage{array}

\usepackage{url}

\definecolor{gnblue6}{RGB}{0,0,0}

\newcommand{\de}{\mathrm{d}}

\newcommand{\mc}{\mathcal}

\newcommand{\diag}{\mathrm{diag}}

\newcommand{\argmin}[2] {\mathrm{arg}\min_{#1}#2}

\newif\ifsubmittedtoIEEE
\submittedtoIEEEfalse
\newcommand{\ieeenotice}{\ifsubmittedtoIEEE This work has been submitted to the IEEE for possible publication. Copyright may be transferred without notice, after which this version may no longer be accessible. \fi}

\begin{document}

\title{Global Stability Certificates for Asymmetric Firing-Rate Networks}

\author{William Retnaraj \quad Simone Betteti \quad Francesco Bullo \quad Jorge Cort\'es\thanks{\ieeenotice{}This work was partially supported by MURI ARO Award W911NF-24-1-0228 (W. Retnaraj, J. Cortés, and F. Bullo) and by IT4LIA AI Factory project EHPC-AIF-2026PG01-103 (S. Betteti).
W. Retnaraj and J. Cort\'es are with the University of California San Diego, {\tt \footnotesize \{wretnaraj,cortes\}@ucsd.edu}, S. Betteti is with the Italian Institute of Artificial Intelligence for Industry, {\tt \footnotesize simone.betteti@ai4i.it}, and F. Bullo is with the University of California Santa Barbara,
{\tt \footnotesize bullo@ucsb.edu}.
}}
\maketitle

\begin{abstract}
Firing-rate (FR) networks capture the mesoscale interactions of brain populations in an analytically tractable manner.
While widely used by experimental and computational neuroscientists in applications ranging from the approximation of spiking models to whole-brain dynamics and control, the theoretical understanding of their equilibria and stability remains fragmented.
A well-known challenge is establishing the stability of FR models under asymmetric neuronal interactions, a setting highly relevant to biological plausibility and applications.
Existing global stability results for asymmetric FR networks often impose restrictive connectivity conditions or require the synaptic and dissipation matrices to commute.
Drawing inspiration from classical stability results for asymmetric Hopfield counterparts, we prove through Lyapunov arguments that a single linear matrix inequality, characterizing Lyapunov diagonal stability (LDS), guarantees global exponential stability of a unique equilibrium on the entire state space for FR networks with componentwise firmly nonexpansive activations.
We also establish connections with prior work on analog mean-field optimization through convex potentials, providing a convex-analytic interpretation of our Lyapunov function.
To further strengthen the reader's intuition, we specialize the treatment to a parameterized family of linear-threshold networks (LTNs), whose asymptotic limits isolate two mechanisms underlying LTN stability: saturation-induced switching and set-constrained linear dissipation.
Lastly, we present two examples from the neuroscience literature, demonstrating how the LDS certificate enlarges previously established sufficient stability regions and provides a complementary global approach to local bifurcation analysis of excitatory-inhibitory models.
\end{abstract}

\section{Introduction}
Firing-rate (FR) models are a fundamental class of recurrent neural networks in theoretical and applied neuroscience. 
They describe the state-evolution of population-level neural activity through average firing rates, providing a macroscopic and interpretable description of neural dynamics. 
Macroscopic descriptions of neural circuits are central in many applications where one seeks to reason about, predict, or influence \textit{aggregate} neural activity, including neurostimulation, neurorehabilitation, and model-based studies of brain disorders~\cite{SRA-SRG-TSS:12, NS-BC-JV:15}. 
In these settings, FR models offer a natural interface with systems-and-control methods: external inputs act as interventions, recurrent couplings encode interactions, and equilibria describe steady activity patterns.

\subsection{Literature review}
FR networks~\cite{DP-ALF:05} are autonomous dynamical systems modeling average neural activity, closely related to Hopfield-type neural networks~\cite{HJJ:82, HJJ:84}. 
Let \(W\) and \(D\) be the synaptic and the diagonal dissipation matrices respectively, and let \(\Phi\) be a componentwise activation function with fixed input \(u\), their dynamical equations are:
\begin{align}
    \dot x &= -Dx + \Phi(Wx + u)\tag{FR}\label{eq:FR_init}\\
    \dot x &= -Dx + W\Phi(x) + u\tag{Hopfield}\label{eq:Hopfield}
\end{align}

Both~\eqref{eq:FR_init} and~\eqref{eq:Hopfield} admit an energy function~\cite{SB-GB-FB-SZ:25, CMA-GS:83} as long as the matrix $W$ of interaction between neurons is symmetric.
Under the symmetry assumption, trajectories of both systems converge to the set of equilibria, and generic trajectories evolve towards one of the locally stable equilibrium points, depending on the initial condition, a mechanism designed to model pattern completion~\cite{GW-KWM-NR:14}. 
Symmetry, however, is restrictive: neural connections are directed, often constrained by an excitatory-inhibitory structure.
Biologically-relevant interaction matrices, which satisfy Dale's law~\cite{BVJ-BA-SM:22} (homogeneous column-sign), are fundamentally asymmetric.

In the asymmetric case, global convergence is no longer guaranteed by classical energy arguments, and recurrent networks may exhibit multistability, oscillations, or chaotic behavior. 
Existing sufficient conditions for asymmetric Hopfield-type networks include weak diagonal dominance~\cite{XZP-KCP:95}, Volterra or Lyapunov diagonal stability (LDS)~\cite{FM-TA:95}, absolute-stability and Lur'e-system criteria~\cite{WBG-YX:91}, M-matrix and contraction-type conditions~\cite{MK:92,TC-ASI:01}, and LMI-based formulations for continuous-time recurrent neural networks~\cite{ZH-WZ-LD:14}. 
The presented results form a substantial stability theory for asymmetric Hopfield-type dynamics, but they do not directly address FR models, where the nonlinearity acts after recurrent-input aggregation.
While there are results that connect the stability of Hopfield dynamics and FR dynamics~\cite{KM-FF:12}, they require an invertible \(W\) and \(D = dI\), which gives an exact change of coordinates between the FR and Hopfield states.
This mismatch motivates the direct analysis of global convergence for FR models.

Existing global stability guarantees for asymmetric FR networks impose restrictions on either the recurrent couplings or the activation functions. 
For excitatory-inhibitory networks, the Lyapunov construction in~\cite{HS-TR-JL-JH:97} assumes symmetric coupling within each population and antisymmetric coupling between populations. 
Thus, an excitatory projection onto an inhibitory neuron must be matched by an inhibitory return projection of the same magnitude, excluding both one-way connections and unequal reciprocal strengths. 
Dominance-based criteria in~\cite{SH-JW:02} allow asymmetric weights, but bounding the recurrent couplings by their magnitudes can obscure the stabilizing effect of negative feedback.
Recent work proves global exponential stability for a special case of~\eqref{eq:FR_init} known as linear-threshold networks (LTN) under \(\mathcal L\)-stability~\cite{EN-JC:21}, which relies on the existence of a common quadratic Lyapunov certificate that requires \(2^n\) simultaneous LMIs for verification, where \(n\) is the number of neuron populations. 

Hu and Wang~\cite{SH-JW:02} asked whether LDS alone guarantees global exponential stability (GES) of~\eqref{eq:FR_init}, and proved it under the additional commutativity condition \(WD=DW\) for Lipschitz, weakly-increasing activation functions~\cite[Theorem~6]{SH-JW:02}. Dropping commutativity was later conjectured to preserve global asymptotic stability~\cite{BS-RW-DA:25,RW-BS-DA:26}.
The commutativity condition is restrictive, as \((d_i - d_j)W_{ij} = 0\) must hold for each \(i\) and \(j\), implying that populations with unequal dissipation rates cannot interact with each other, which is at odds with hierarchical brain circuits~\cite{BMK-FS:16, SM-IN-ML:23} where differences in timescale and dissipation rates occur.
We remove this barrier for the same activation class, normalized to 1-Lipschitz weakly-increasing (henceforth firmly nonexpansive or FNE) activations.
Our certification of exponential rather than merely asymptotic stability opens the door to robustness and ISS-type studies.

We also aim to shed light on the dynamical mechanisms that guarantee global stability for the LTN.
We achieve this by means of introducing a one-parameter family of LTNs that preserves the LDS condition, called the \(\tau\)-LTN family. 
The limits of this family yield degenerate systems that have their own Lyapunov functions certifying global stability under LDS. 

\subsection{Statement of contributions}
\begin{enumerate}[(i)]
    \item We construct an integral Lyapunov function for FR networks, admitting a Fenchel-Young gap representation, and establish its exponential decay and quadratic coercivity under LDS.

    \item We prove that LDS guarantees GES on \(\R^n\) for componentwise FNE activations, without requiring \(WD=DW\). The exponential constants are uniform over activations and constant inputs, thereby resolving and strengthening the GAS conjecture in~\cite{BS-RW-DA:25,RW-BS-DA:26}.

    \item We establish GES of every finite member of the \(\tau\)-LTN family and also establish GES of the fast limit (\(\tau~\rightarrow~0^+\)) and strong GES of the slow limit (\(\tau~\rightarrow~\infty\)) under LDS.
    These limits isolate the mechanisms of constrained dissipation and saturation-induced switching underlying FR dynamics.

    \item Through two neuroscience case studies, we demonstrate how LDS enlarges previously established sufficient stability regions and provides global stability guarantees complementary to local bifurcation analysis.
\end{enumerate}

The preliminary IEEE CDC version~\cite{RW-BS-DA:26} introduced the $\tau$-LTN family and established stability properties of its asymptotic limiting systems under LDS. 
The present work resolves the underlying global stability conjecture for linear-threshold networks and, more generally, establishes GES on \(\R^n\) for FR networks with componentwise FNE activations. 
The resulting theory guarantees GES of every finite member of the $\tau$-LTN family and strengthens the slow-limit stability result~\cite[Theorem VI.6]{RW-BS-DA:26} to strong GES for every constant input.
Along with furnishing full proofs of the preliminary work, we further develop quantitative convergence estimates and demonstrate the applicability of the general stability certificate through neuroscience case studies.

The remainder of the paper is organized as follows. Section~\ref{sec:SIprelim} collects notation and the required background. 
Section~\ref{sec:problem_setup} introduces the FR model and states the stability problem. 
Section~\ref{sec:FR_stab} presents the main Lyapunov function and the global stability theorems. 
Section~\ref{sec:t-LTN} specializes the analysis to clipped linear-threshold networks, introduces the \(\tau\)-LTN family, and studies its projected and hard-selector limits. 
Section~\ref{sec:case_studies} evaluates the certificate on two models from theoretical neuroscience. 
The discussion and conclusions summarize the scope and limitations of the results.

\section{Preliminaries}
\label{sec:SIprelim}
\subsection{Notation}
Define the set \([n]=\{1,\dots, n\}\) for \(n>0\).
Denote the set of all reals as \(\R\), the \(n\)-dimensional Euclidean space of vectors by \(\R^n\), and the \(n\times m\)-dimensional Euclidean space of matrices by \(\R^{n\times m}\).
For this section, let \(z\in \R\) and let \(x, y \in \mathbb R^n\).
Denote \(x = [x_1,\dots, x_n]^{\top}\).
Let \([z]_0^m = \max{(0, \min{(z, m)})}\) with \(m>0\).
When applied to \(x\in \R^n\), \([x]_0^m\) is to be understood elementwise.
Define the positive (resp. negative) part of \(z\) as \((z)_+ = \max(0,\, z)\) (resp. \((z)_- = -\min(0,\, z)\)). 
Define \(\bf 1_n\) to be the \(n\)-dimensional all-ones vector or simply \(\bf 1\) when the dimension is clear from the context. 
Let \(\X\subset \R^n\).

Let \(\mathbb D^n_+\) (resp. \(\mathbb D^n_{\geq 0}\)) be the space of all positive (nonnegative) diagonal matrices.
For this section, let \(A \in \R^{n\times n}\) be a real-valued square matrix.
Let \(A_i \in \R^n\) represent the \(i\)th row of \(A\) so that \(A = [A_1, \dots, A_n]^\top\).
Let \(A_{ij} \in \R\) represent the entry in the \(i\)th row and \(j\)th column of \(A\).
By \(\lambda_\text{max}(A)\) and \(\lambda_\text{min}(A)\) we denote the largest and smallest eigenvalues of a symmetric matrix \(A\).
By \(\sigma_{\mathrm{max}}(B)\) and \(\sigma_{\mathrm{min}}(B)\) we denote the largest and smallest singular values of an matrix \(B \in \R^{m\times n}\).
Denote \(\diag(d_1, \dots, d_n)\) as the diagonal matrix with scalars \(d_1, \dots, d_n\) on the diagonal.
We denote the identity matrix in \(\mathbb R^{n\times n}\) by \(I_n\), and drop the subscript when the dimension is clear.
By \(A\succ 0\) (resp. \(A \prec 0\)), we mean that \(A\) is positive definite (resp. negative definite).
Let \(\lVert x \rVert_P\) be the \(P\)-weighted Euclidean 2-norm of \(x\) for \(P \succ 0\).
If \(P= I\), the above becomes \(\lVert x \rVert_2\) or simply \(\lVert x \rVert\), the Euclidean 2-norm.
We say that \(A\) is Lyapunov diagonally stable (\(A \in \mc LDS\)) if \(A^\top \Lambda + \Lambda A \prec 0\) holds for some \(\Lambda \in \mathbb D^n_+\), which is called the diagonal certificate.

Let \(\mathfrak B(X)\) be the collection of all subsets of set \(X\).
Define the convexified hard-selector map \(h:\R \rightarrow \mathfrak B([0,1])\) and its vector equivalent \(\mc H: \R^n \rightarrow \mathfrak B([0,1]^n)\) as
\begin{equation}\label{eq:hard_sel_cvx}
    h(z) = 
    \begin{cases}
    \{0\}, & z<0,\\
    [0,1], & z=0,\\
    \{1\}, & z>0;
    \end{cases}
    \qquad
    \mc H(x) 
    = 
    \begin{bmatrix}
        h(x_1)\\ \vdots\\ h(x_n)
    \end{bmatrix}.
\end{equation}

A function \(\phi:\X\rightarrow \R\), \(\X\subseteq \R\), for all \(z_1,  z_2 \in \X\), is FNE if \((\phi(z_1) - \phi(z_2))^2 \le (\phi(z_1) - \phi(z_2))(z_1 - z_2)\) and weakly-increasing if \(\phi(z_1) \leq \phi(z_2)\) for all \(z_1 \leq  z_2\).

We introduce some notions of stability for completeness below.
Assume that the dynamical system is \(\dot x = f(x)\), and that its solutions are forward invariant in \(\X\). 

\begin{definition}\longthmtitle{Global asymptotic stability (GAS)}
    An equilibrium \(x^\star \in \X\) of the dynamical system \(\dot x(t)  = f(x(t))\) where \(x(t) \in \X\) for all \(t\geq0\) is globally asymptotically stable (GAS) if it is Lyapunov stable relative to \(\X\) and \(x(t)\to x^\star\) as \(t\to\infty\) for every initial condition in \(\X\).
\end{definition}

\begin{definition}\longthmtitle{Global exponential stability (GES)}
    An equilibrium \(x^\star \in \X\) of the dynamical system \(\dot x(t)  = f(x(t))\) where \(x(t) \in \X\) for all \(t\geq0\) is globally exponentially stable (GES) if there exist constants \(C\ge1\) and \(\alpha>0\) such that
    \[\|x(t) - x^\star\|_2\leq C \mathrm e^{-\alpha t} \|x_0 - x^\star\|_2\]
    for all \(t\geq0\) and each \(x_0 = x(0) \in \X\).
\end{definition}

\section{Problem setup}\label{sec:problem_setup}
\begin{figure*}[t]
    \centering
    \includegraphics[width=1\linewidth]{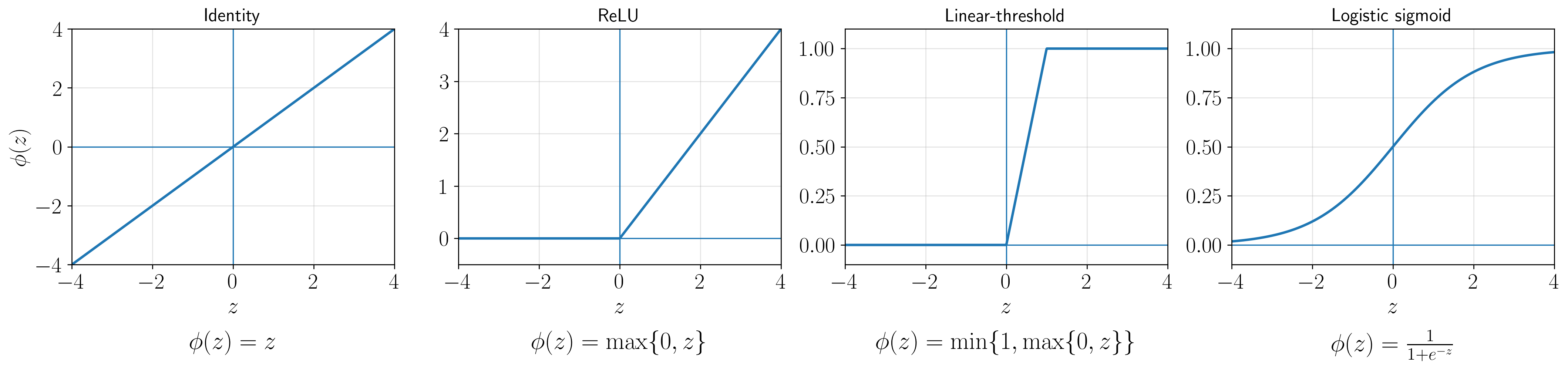}
    \caption{Common activation functions satisfying Assumption~\ref{as:activation}.}
    \label{fig:activ}
\end{figure*}

The FR model is an autonomous dynamical system describing the activity of interacting neural populations. 
Let \(W \in \mathbb{R}^{n \times n}\) denote the synaptic matrix and let \(D \in \mathbb{D}^n_+\) denote the diagonal leak matrix. 
Let \(x\in\R^n\) collect the average firing rates of \(n\) populations. 
The entries of \(W\) may encode excitatory (positive) or inhibitory (negative) interactions, whereas \(D\) governs population-specific leak; allowing \(D\neq dI\) captures heterogeneous dissipation across populations. 
Notice that the heterogeneous case cannot be reduced to the \(D = I\) case by state transformation.
The FR dynamics are
\begin{equation}\label{eq:FR}\tag{FR}
    \dot x = f_{\text{FR}}(x) = -Dx + \Phi(Wx + u).
\end{equation}
The activation \(\Phi\) acts componentwise; examples include the linear-threshold, rectified linear unit (ReLU), and logistic sigmoid functions shown in Figure~\ref{fig:activ}. 
The precise assumptions are stated in Assumption~\ref{as:activation} below. 
We denote the natural FR state space by \(\X_\Phi:=D^{-1}\Phi(\R^n)\); Proposition~\ref{prop:FR_wellposed} shows that this set is forward invariant.
Note that the choice of \(\Phi\) can potentially lead to negative `firing rates' in which case \(x\) can be considered transformed neural activity.

\begin{assumption}\longthmtitle{Firmly-nonexpansive diagonal activation functions}\label{as:activation}
    Consider the diagonal activation function \(\Phi(x) = [\phi_1(x_1), \dots, \phi_n(x_n)]^\top \in \R^n\) for each \(x \in \R^n\).
    Let \(i\in[n]\), and \(\mathcal I_i := \phi_i(\mathbb R)\).
    Assume that for each \(i\), \(\phi_i\) is FNE.
\end{assumption}

\begin{remark}\longthmtitle{Implications of the activation function assumptions}
    \label{rem:activation}
    FNE in Assumption~\ref{as:activation} is exactly equivalent to \(\phi_i\) being 1-Lipschitz and weakly-increasing.
    If instead each \(\phi_i\) is weakly increasing and \(\bar\ell_i\)-Lipschitz, then \(\hat\phi_i(s)=\phi_i(s/\bar\ell_i)\) is FNE and \(\Phi(Wx+u)=\hat\Phi(\bar LWx+\bar Lu)\) with \(\bar L=\diag(\bar\ell_1,\dots,\bar\ell_n)\); all results then apply under \(\bar LW-D\in\mc{LDS}\), which is equivalent to \(W-D\bar L^{-1}\in\mc{LDS}\).
    Strict monotonicity and invertibility are not required; flat portions such as those of the clipped linear-threshold activation are allowed.
    Notice that \(\mathcal I_i\) can be open, closed, or half-open.
    Examples include the identity, linear-threshold, rectified linear unit (ReLU), softplus, and logistic sigmoid. Figure~\ref{fig:activ} illustrates common examples.
\end{remark}

Motivated by the role of diagonal stability of $W-D$ in Hopfield networks~\cite{FM-TA:95}, we address the following problem for the FR architecture.

\begin{problem}\longthmtitle{LDS implies GAS of FR equilibria}
\label{prob:LDS-GAS}
    Consider~\eqref{eq:FR} with \(D\in\mathbb D_+^n\), \(W\in\R^{n\times n}\), and activation satisfying Assumption~\ref{as:activation}. 
    Determine whether \(W-D\in\mathcal{LDS}\) guarantees, for each constant \(u\in\R^n\) and every initial condition \(x_0 \in \X_\Phi\), a unique equilibrium that is GAS on \(\X_\Phi\).
\end{problem}
The question dates back to Hu and Wang~\cite{SH-JW:02}, who asked whether \(W-D\bar L^{-1}\in\mc{LDS}\), with \(\bar L\) the diagonal matrix of Lipschitz constants, guarantees GES of~\eqref{eq:FR} for every input. 
They answered it only under the commutativity condition \(WD=DW\)~\cite[Theorem~6]{SH-JW:02}, for an activation class that coincides with Assumption~\ref{as:activation} after the rescaling of Remark~\ref{rem:activation}. 
Commutativity requires \((d_i-d_j)W_{ij}=0\) for all \(i,j\), which forbids coupling between populations with different leak rates. 
Dropping it was conjectured in~\cite{BS-RW-DA:25} and supported by Monte Carlo simulations in dimensions \(n=3,4,5\), but the classical Lur'e--Postnikov constructions~\cite{REK:63} do not directly accommodate heterogeneous diagonal dissipation.
We solve this problem in Section~\ref{sec:FR_stab}.
In addition, we extend the GAS result to global exponential stability (GES).
\begin{problem}\longthmtitle{LDS induced GES}\label{prob:LDS-GES}
    Consider~\eqref{eq:FR} with all the assumptions of Problem~\ref{prob:LDS-GAS}. 
    Determine if, for every initial condition \(x_0 \in \R^n\), the unique equilibrium point $x^\star$ is GES in all of \(\R^n\), for exponential constants independent of the fixed input \(u\) and the activation function.
\end{problem}
Section~\ref{sec:FR_stab} answers Problem~\ref{prob:LDS-GES} affirmatively. 

\section{Firing-rate network stability}
\label{sec:FR_stab}

For each \(i \in [n]\), we define \(\underline{l_i} := \inf \mathcal{I}_i \in [-\infty, +\infty)\) and \(\overline{l_i} := \sup \mathcal{I}_i \in (-\infty, +\infty]\).
Equivalently,
\begin{equation}
    \X_\Phi :=\{x\in\R^n: d_i x_i\in\mathcal I_i,\ i\in[n]\} = \prod_{i=1}^n d_i^{-1}\mathcal I_i.
\end{equation}

\begin{proposition}\longthmtitle{FR well-posedness}
\label{prop:FR_wellposed}
    Let Assumption~\ref{as:activation} hold. Then the vector field of~\eqref{eq:FR} is globally Lipschitz, so for each \(u\in\R^n\) and each initial condition \(x(0)\in\R^n\), system~\eqref{eq:FR} admits a unique solution \(x:[0,\infty)\to\R^n\). Moreover, the set \(\X_\Phi\) is forward invariant under~\eqref{eq:FR}.
\end{proposition}
\begin{proof}
    Global Lipschitzness of the vector field (Assumption~\ref{as:activation}) gives, for each \(x(0)\in\R^n\), a unique solution defined for all \(t\ge0\); forward invariance of \(\X_\Phi\) is proved in Appendix~\ref{app:wellposed}, of which the linear-threshold case is the special case \(\Phi=[\cdot]_0^1\).
\end{proof}

The following results characterize the uniqueness of equilibrium for the FR.
\begin{proposition}\longthmtitle{Unique FR equilibrium under LDS}
\label{prop:FR_uniq}
    Let Assumption~\ref{as:activation} hold. If \(W-D\in\mc LDS\), then for every \(u\in\R^n\), system~\eqref{eq:FR} admits a unique equilibrium \(x^\star\in\X_\Phi\).
\end{proposition}
\begin{proof}
    Let \(A=W-D\), and let \(\Lambda\in\mathbb D_+^n\) be an LDS certificate for \(A\). We first show that \(D-KW\) is nonsingular for every diagonal \(K\) satisfying \(0\preceq K\preceq I\). Suppose \((D-KW)v=0\). If \(k_i>0\), then \(W_i^\top v=d_iv_i/k_i\), so \(A_i^\top v=d_iv_i(1/k_i-1)\). If \(k_i=0\), then \(v_i=0\). Thus \(v_iA_i^\top v\ge0\) for every \(i\), and hence \(v^\top\Lambda Av=\sum_{i=1}^n\lambda_i v_iA_i^\top v\ge0\).
    This contradicts \(A^\top\Lambda+\Lambda A\prec0\), unless \(v=0\). Therefore \(D-KW\) is nonsingular.

    Since \(\{K\in\mathbb D^n_{\geq 0}:0\preceq K\preceq I\}\) is compact, there exists \(m>0\) such that \(\sigma_{\min}(D-KW)\ge m\) for every \(0\preceq K\preceq I\).

    To complete the existence and uniqueness argument, consider \(G(x)=-f_{\text{FR}}(x)\) for $u\in\R^n$ fixed. For any \(x,y\in\R^n\), the scalar secant slopes of the component activations define a diagonal matrix \(K(x,y)\), with \(0\preceq K(x,y)\preceq I\), such that \(\Phi(Wx+u)-\Phi(Wy+u)=K(x,y)W(x-y)\).
    Hence
    \(G(x)-G(y)=(D-K(x,y)W)(x-y)\) or \(\|G(x)-G(y)\|\ge m\|x-y\|\).
    Thus \(G\) is injective and proper. By invariance of domain, \(G(\R^n)\) is open; properness implies that \(G(\R^n)\) is closed. Since \(\R^n\) is connected and \(G(\R^n)\neq\varnothing\), it follows that \(G(\R^n)=\R^n\). Therefore \(G\) has a unique zero \(x^\star\). Finally, \(Dx^\star=\Phi(Wx^\star+u)\in\prod_i\mathcal I_i\), so \(x^\star\in\X_\Phi\), as claimed.
\end{proof}

On the FR domain \(\X_\Phi\), we construct the integral Lyapunov function
\begin{equation}\label{eq:FR_Lyap_int}
    V_\Phi(x)=\sum_{i=1}^n\lambda_i\int_{a_i}^{W_i^\top x+u_i}
    \bigl(\phi_i(r)-d_ix_i\bigr)\,\de r,
\end{equation}
where \(a\in\Phi^{-1}(Dx)\) and \(\Lambda=\diag(\lambda_1,\ldots,\lambda_n)\succ0\) is a diagonal weight, chosen as an LDS certificate when \(W-D\in\mc LDS\).
Each integral measures the accumulated discrepancy between the activation response and its current leak value.

There is a natural convex-analytic representation. Define the convex primitive \(\psi_i(z)=\int_0^z\phi_i(r)\,\de r\), so that \(\psi_i'=\phi_i\), and write \(\beta_i=W_i^\top x+u_i\) and \(y_i=d_ix_i\). Since \(\phi_i(a_i)=y_i\), the Fenchel equality gives \(\psi_i^*(y_i)=a_i y_i-\psi_i(a_i)\). Thus the integral can also be written as a Fenchel-Young gap:
\begin{equation}\label{eq:FR_Lyap_FY}
    V_\Phi(x)=\sum_{i=1}^n\lambda_i
    \bigl[\psi_i(\beta_i)+\psi_i^*(y_i)-\beta_i y_i\bigr].
\end{equation}
This use of convex primitives and their conjugates is related to the convex-potential framework for analog mean-field optimization developed by Elfadel~\cite{IE:95}, while the gap form also resembles the generalized kinetic energy construction in~\cite{HS-TR-JL-JH:97}.
Here the gap serves as a Lyapunov function for potentially asymmetric FR interconnections: the LDS condition on \(W-D\), rather than a symmetric network potential or reciprocal E--I interactions, supplies dissipation. The integral representation remains valid for noninvertible and nonsmooth FNE activations, including flat segments.

The following proposition establishes its properties directly from monotonicity and the Lipschitz bound on the activation.

\begin{proposition}\longthmtitle{Firing-rate Lyapunov function}
\label{prop:FR_Lyap}
    Let Assumption~\ref{as:activation} hold and let \(\Lambda\in\mathbb D_+^n\). The function \(V_\Phi:\X_\Phi\to\R\) defined in~\eqref{eq:FR_Lyap_int} is finite and independent of the choice of \(a\in\Phi^{-1}(Dx)\). Moreover,
    \begin{enumerate}[(i)]
        \item (Local Lipschitzness) \(V_\Phi\) is locally Lipschitz relative to \(\X_\Phi\), and Lipschitz on every compact subset of \(\X_\Phi\);
        \item (Equilibrium) \(V_\Phi(x)\ge0\), with equality if and only if \(f_\textup{FR}(x)=0\);
        \item (Positive definite) under \(W - D \in \mc LDS\), \(V_\Phi\) is positive definite with respect to the unique equilibrium \(x^\star\in\X_\Phi\);
        \item (Comparisons) for every \(x\in\X_\Phi\), given \(W-D\in\mc LDS\),
        \[V_\Phi(x)\ge\tfrac12\|f_\textup{FR}(x)\|_\Lambda^2 \ge\tfrac12\lambda_{\min}(\Lambda)m^2\|x-x^\star\|^2.\]
        where \(m=\min\{\sigma_{\min}(D-SW) : {S\in \mathbb D^n_{\geq 0}, 0\preceq S\preceq I}\}\) and \(x^\star\) is unique. 
        If \(W-D \notin \mc LDS\), the first inequality holds but the second need not.
    \end{enumerate}
\end{proposition}
\begin{proof}
    Let \(y_i=d_ix_i\), \(\beta_i=W_i^\top x+u_i\), and choose \(\phi_i(a_i)=y_i\) for every \(i\in[n]\). 
    Notice that\[f_{\textup{FR},i}(x)=\phi_i(\beta_i)-y_i=\phi_i(\beta_i)-\phi_i(a_i).\]
    Each integral is finite by continuity. 
    If \(a_i\) and \(a'_i\) are preimages of the same \(y_i\), monotonicity makes \(\phi_i-y_i\) zero between them; hence the integral is independent of the selected preimage \(a\). 

    (i) Let \(\Omega\subset\X_\Phi\) be compact.
    The outputs \(y_i(x)\), \(x\in\Omega\), lie in a compact interval
    whose endpoints belong to the range of \(\phi_i\).
    By continuity and monotonicity, we may choose all preimages
    \(a_i(x)\) between fixed preimages of these endpoints.
    Preimage independence allows us to use these bounded selections.
    The maps \(x\mapsto y_i\) and \(x\mapsto\beta_i\) are affine.
    To compare the integrals at \(x,z\in\Omega\), split them at their upper and lower limits. On the interval between \(a_i(x)\) and \(a_i(z)\), monotonicity places \(\phi_i(s)\) between \(y_i(x)\) and \(y_i(z)\). 
    Thus the change from the lower limit is bounded by
    \[|a_i(x)-a_i(z)|\,|y_i(x)-y_i(z)|,\]
    which is at most a constant times \(\|x-z\|\), since the preimages are bounded and \(y_i\) is affine. The changes from the upper limit and from \(y_i\) in the integrand have the same bound: all integration limits and integrands are bounded, and \(y_i,\beta_i\) are affine. 
    Hence each integral term is Lipschitz on \(\Omega\). 
    Summing over \(i\) gives the claim; the same estimates on relative neighborhoods give local Lipschitzness.

    (ii) To show that \(V_\Phi(x)\geq0\) for all \(x\in\X_\Phi\), we show that each summand is nonnegative. 
    The \(i\)th integral is \[\int_{a_i}^{\beta_i}(\phi_i(s)-\phi_i(a_i))\,\de s.\] Since \(\phi_i\) is FNE, it is weakly-increasing. 
    Thus, if \(\beta_i>a_i\), the integrand is nonnegative on \([a_i,\beta_i]\), and if \(\beta_i<a_i\), the integrand is nonpositive on \([\beta_i,a_i]\), so the oriented integral is again nonnegative.

    An integral term is zero if and only if \(\phi_i(\beta_i)=\phi_i(a_i)=y_i\). Thus \(V_\Phi(x)=0\) if and only if \(\Phi(Wx+u)=Dx\), or equivalently, \(f_\textup{FR}(x)=0\).

    (iii) Under the LDS condition, uniqueness of equilibrium follows from Proposition~\ref{prop:FR_uniq}. Thus, by (ii), \(V_\Phi(x)=0\) if and only if \(x=x^\star\), so \(V_\Phi\) is positive definite with respect to \(x^\star\) on \(\X_\Phi\).

    (iv) We prove the lower quadratic comparison coordinatewise. Fix \(i\in[n]\), and write \(f_i=f_{\textup{FR},i}(x)\). 
    Suppose first that \(\beta_i\geq a_i\). 
    Then \(f_i\geq0\), and \(1\)-Lipschitzness gives \(f_i\leq\beta_i-a_i\). 
    Also, for \(s\in[\beta_i-f_i,\beta_i]\), \(\phi_i(s)-\phi_i(a_i)\geq f_i-(\beta_i-s)\). 
    Hence 
    \begin{align*}
    \int_{a_i}^{\beta_i}(\phi_i(s)-\phi_i(a_i))\,\de s
    &\geq\int_{\beta_i-f_i}^{\beta_i}(f_i-(\beta_i-s))\,\de s\\
    &=\frac12 f_i^2.
    \end{align*} 
    If \(\beta_i<a_i\), the same argument with the orientation reversed gives the same bound. 
    Therefore each integral term is at least \(\frac12 f_{\textup{FR},i}(x)^2\). 
    Multiplying by \(\lambda_i\) and summing gives \[V_\Phi(x)\geq \frac12\|f_\textup{FR}(x)\|_\Lambda^2.\]
    Under LDS, the secant argument of Proposition~\ref{prop:FR_uniq} gives \(\|f_\textup{FR}(x)\|\ge m\|x-x^\star\|\), and hence the stated equilibrium comparison.
\end{proof}

To differentiate the integral along trajectories, we do not require a differentiable or Lipschitz inverse activation. The following observation handles flat portions of the activation as well.
\begin{lemma}\longthmtitle{Chain rule for the activation integral}\label{lem:FR_integral_chain}
    Let \(b,v\) be continuously differentiable, with \(v(t)\in\mathcal I_i\), and choose \(a(t)\in\phi_i^{-1}(v(t))\). Then
    \[I(t):=\int_{a(t)}^{b(t)}(\phi_i(s)-v(t))\,\de s\]
    is locally absolutely continuous and, for a.e.\ \(t\),
    \begin{equation}\label{eq:FR_integral_chain}
    \dot I=(\phi_i(b)-v)\dot b-(b-a)\dot v.
    \end{equation}
\end{lemma}
\begin{proof}
    Let \(F(r)=\int_0^r\phi_i(s)\,\de s\) and define
    \[J(t)=v(t)a(t)-F(a(t)).\]
    Preimage independence makes \(J\) independent of the selection.
    Monotonicity gives, for any \(s,t\),
    \[a(t)(v(s)-v(t))
    \le J(s)-J(t)
    \le a(s)(v(s)-v(t)).\]
    On each compact time interval, we may choose bounded preimages,
    so this inequality and the continuous differentiability of \(v\)
    imply that \(J\) is locally Lipschitz.

    At every differentiability point \(t\) of \(J\), the first
    inequality shows that the function
    \(s\mapsto J(s)-a(t)v(s)\) has a minimum at \(s=t\).
    Hence, \(\dot J(t)=a(t)\dot v(t)\) for a.e. \(t\).
    Finally, \(I(t)=F(b(t))-b(t)v(t)+J(t)\) is locally absolutely continuous, and differentiation gives
    \(\dot I=(\phi_i(b)-v)\dot b-(b-a)\dot v\) for a.e. \(t\).
\end{proof}

We now establish the decay and state comparison properties of \(V_\Phi\) under LDS. These are the ingredients for the all-space GES result that follows.
\begin{theorem}\longthmtitle{Exponential decay of the integral Lyapunov function}
\label{prop:FR_decay}\label{thm:FR_decay}
    Let Assumption~\ref{as:activation} hold and suppose \(A=W-D\in\mc LDS\), with a diagonal certificate \(\Lambda\succ0\). 
    Let \(R=-\tfrac12(A^\top\Lambda+\Lambda A)\succ0\), \(\mu=\lambda_{\min}(\Lambda^{-1/2}R\Lambda^{-1/2})\), and \(\rho=\min\{2\mu,d_{\min}\}\).
    Then, for every constant \(u\in\R^n\) and every solution of~\eqref{eq:FR} starting in \(\X_\Phi\),
    \begin{equation}\label{eq:FR_Lyap_decay}
        V_\Phi(x(t))\le \mathrm e^{-\rho t}V_\Phi(x(0)),\qquad t\ge0.
    \end{equation}
    Moreover, for any \(0<b\le d_{\min}\) such that \(Q_b:=R-\tfrac b2\Lambda\succ0\),
    \begin{equation}\label{eq:FR_state_lower}
        V_\Phi(x)\ge b\|x-x^\star\|_{Q_b}^2
        \ge c_b\|x-x^\star\|^2
    \end{equation} where \(c_b=b\lambda_{\min}(Q_b)>0\).
    In particular, \(x^\star\) is GAS relative to \(\X_\Phi\).
\end{theorem}
\begin{proof}
    Write \(f=f_\textup{FR}(x)\), \(\beta_i=W_i^\top x+u_i\), \(y_i=d_ix_i\), and choose \(a_i\in\phi_i^{-1}(y_i)\). Set \(q_i=(\beta_i-a_i)f_i\), \(\delta_i=q_i-f_i^2\ge0\), and \(H_i=\int_{a_i}^{\beta_i}(\phi_i(r)-y_i)\,\de r\).
    Besides the lower bound in Proposition~\ref{prop:FR_Lyap}(iv), monotonicity and unit Lipschitzness give the sharp scalar bounds
    \begin{equation}\label{eq:FR_scalar_bounds}
        \tfrac12 f_i^2\le H_i\le q_i-\tfrac12 f_i^2
        =\delta_i+\tfrac12 f_i^2.
    \end{equation}
    For the upper bound, when \(\beta_i\ge a_i\), the integrand lies below \(\min\{r-a_i,f_i\}\); integrating this upper envelope gives \(q_i-f_i^2/2\). The reverse orientation is analogous.

    Lemma~\ref{lem:FR_integral_chain} now yields the exact dissipation identity
    \begin{equation}\label{eq:FR_exact_dissipation}
        -\dot V_\Phi=f^\top Rf+\sum_i\lambda_i d_i\delta_i.
    \end{equation}
    Since \(R\succeq\mu\Lambda\) and \(V_\Phi\le\tfrac12\|f\|_\Lambda^2+\sum_i\lambda_i\delta_i\), we obtain
    \[\dot V_\Phi\le-\mu\|f\|_\Lambda^2
    -d_{\min}\sum_i\lambda_i\delta_i\le-\rho V_\Phi,\]
    proving~\eqref{eq:FR_Lyap_decay}.

    To prove the sharper state comparison, choose \(b\) as in the statement. Combining~\eqref{eq:FR_scalar_bounds} and~\eqref{eq:FR_exact_dissipation} gives
    \[-\dot V_\Phi\ge\|f\|_{Q_b}^2+bV_\Phi
    \ge2\sqrt{bV_\Phi}\,\|f\|_{Q_b}.\]
    Wherever \(V_\Phi>0\), this implies
    \[-\tfrac{\de}{\de t}\sqrt{V_\Phi}\ge\sqrt b\,\|\dot x\|_{Q_b}.\]
    Its integral controls the remaining trajectory length. Thus every trajectory has a limit; continuity of the vector field makes the limit an equilibrium, necessarily \(x^\star\) by Proposition~\ref{prop:FR_uniq}. Integrating to infinity gives \(\sqrt{V_\Phi(x)}\ge\sqrt b\,\|x-x^\star\|_{Q_b}\), proving~\eqref{eq:FR_state_lower}. The case \(V_\Phi=0\) is immediate. Positive definiteness, local continuity, and decay now give GAS.
\end{proof}

We next extend the result from the invariant domain \(\X_\Phi\) to all initial states. 
The auxiliary activation used below depends on the initial error, but the resulting exponential constants do not.

\begin{theorem}\longthmtitle{GES under LDS}\label{th:FR_main}
    Let Assumption~\ref{as:activation} hold and suppose \(A=W-D\in\mc LDS\), with a diagonal certificate \(\Lambda\succ0\). Define \(\mu\) and \(\rho=\min\{2\mu,d_{\min}\}\) as in Theorem~\ref{thm:FR_decay}. Then, for every constant \(u\in\R^n\), system~\eqref{eq:FR} has a unique equilibrium \(x^\star\in\X_\Phi\) that is GES on \(\R^n\). In particular, there exists \(C\ge1\), depending only on \(D,W,\Lambda\), such that
    \begin{equation}\label{eq:FR_allspace_GES}
        \|x(t)-x^\star\|\le C\,\mathrm e^{-\alpha t}\|x(0)-x^\star\|,
    \end{equation}
    for every \(x(0)\in\R^n\) and \(t\ge0\), where \(\alpha=\rho/2=\min\{\mu,d_{\min}/2\}\).
\end{theorem}

\begin{proof}
    Equilibrium existence and uniqueness follow from Proposition~\ref{prop:FR_uniq}. Put \(\beta^\star=Wx^\star+u\), \(e=x-x^\star\), and define
    \[\bar\phi_i(s)=\phi_i(\beta_i^\star+s)-\phi_i(\beta_i^\star).\]
    The error dynamics are
    \begin{equation}\label{eq:FR_error}
        \dot e=-De+\bar\Phi(We),
    \end{equation}
    where \(\bar\Phi\) is diagonal, FNE, and \(\bar\Phi(0)=0\).

    For coordinatewise widths \(B_i\ge0\), define
    \begin{equation}\label{eq:FR_extension}
        \widetilde\phi_{i,B_i}(s)=
        \begin{cases}
            \bar\phi_i(-B_i)+s+B_i,&s<-B_i,\\
            \bar\phi_i(s),&|s|\le B_i,\\
            \bar\phi_i(B_i)+s-B_i,&s>B_i.
        \end{cases}
    \end{equation}
    These extensions are surjective, FNE, and vanish at zero. Consequently, the extended error system
    \begin{equation}\label{eq:FR_extended_error}
        \dot e=-De+\widetilde\Phi_{\mathbf B}(We)
    \end{equation}
    has a globally defined integral Lyapunov function \(V_{\mathbf B}\).

    Let \(b=\min\{\mu,d_{\min}\}\), \(Q_b=R-\tfrac b2\Lambda\succ0\), and \(c_b=b\lambda_{\min}(Q_b)>0\),
    where \(R=-\tfrac12(A^\top\Lambda+\Lambda A)\), as in Theorem~\ref{thm:FR_decay}. Applying that theorem on \(\R^n\) gives
    \begin{equation}\label{eq:FR_extended_bounds}
        V_{\mathbf B}(e)\ge c_b\|e\|^2,\qquad
        V_{\mathbf B}(e(t))
        \le\mathrm e^{-\rho t}V_{\mathbf B}(e(0)),
    \end{equation}
    with constants independent of \({\mathbf B} = [B_1,\dots, B_n]\).

    To bound the initial energy, write \(z_i=(We)_i\), \(y_i=d_ie_i\), and choose \(a_i\in\widetilde\phi_{i,B_i}^{-1}(y_i)\). The unit-slope tails allow \(|a_i|\le B_i+|y_i|\). Let \(\widetilde\psi_i\) be the primitive vanishing at zero. For each output \(v\), a preimage \(a(v)\) with \(|a(v)|\le B_i+|v|\) is a subgradient of \(\widetilde\psi_i^*\) at \(v\). The conjugate is finite and convex on \(\R\), with \(\widetilde\psi_i^*(0)=0\). Integrating the derivative bound gives \(\widetilde\psi_i^*(y)\le B_i|y|+y^2/2\). Since \(\widetilde\psi_i(z)\le z^2/2\), the gap representation gives
    \[\int_{a_i}^{z_i}\bigl(\widetilde\phi_{i,B_i}(r)-y_i\bigr)\,\de r
    \le B_i|y_i|+\tfrac12(|z_i|+|y_i|)^2.\]
    Weighting and summing yields
    \begin{equation}\label{eq:FR_extension_upper}
        V_{\mathbf B}(e)
        \le C_0\|e\|^2+\sum_i\lambda_i d_iB_i|e_i|,
    \end{equation}
    where \(C_0=\tfrac12\bigl(\|\Lambda^{1/2}W\| + \|\Lambda^{1/2}D\|\bigr)^2\).
    Set
    \begin{equation}\label{eq:FR_C1C2}
        L=\left(\sum_i\lambda_i^2d_i^2
        \|W_{i,:}\|^2\right)^{1/2}.
    \end{equation}
    Choose \(C>1\) sufficiently large that
    \begin{equation}\label{eq:FR_K}
        C_0+LC<c_bC^2.
    \end{equation}
    Such a choice exists since \(c_b>0\), and depends only on \(D,W,\Lambda\).
    For instance, any \(C> \operatorname{max}\{1, (L+\sqrt{L^2 + 4c_bC_0})/(2c_b)\}\) works.

    The case \(e(0)=0\) is immediate. Otherwise, let \(r=\|e(0)\|>0\) and choose \(B_i=Cr\|W_{i,:}\|\). By Cauchy--Schwarz and~\eqref{eq:FR_extension_upper},
    \[V_{\mathbf B}(e(0))
    \le(C_0+LC)r^2<c_bC^2r^2.\]
    Along the extended solution starting from \(e(0)\), \eqref{eq:FR_extended_bounds} gives
    \[c_b\|e(t)\|^2
    \le V_{\mathbf B}(e(t))
    \le\mathrm e^{-\rho t}(C_0+LC)r^2
    <c_bC^2\mathrm e^{-\rho t}r^2.\]
    Hence
    \[\|e(t)\|<C\,\mathrm e^{-\rho t/2}\|e(0)\|,
    \qquad t\ge0.\]

    In particular, \(\|e(t)\|<Cr\), so
    \[|(We(t))_i|\le\|W_{i,:}\|\,\|e(t)\|
    \le B_i,\qquad i\in[n].\]
    Thus the extended and original vector fields agree along this trajectory, and uniqueness identifies their solutions. This proves~\eqref{eq:FR_allspace_GES} with \(\alpha=\rho/2=\min\{\mu,d_{\min}/2\}\), uniformly over the activation, input, and initial condition.
\end{proof}

The all-space GES estimate applies to flat, saturating, and strictly increasing FNE activations alike, including ReLU, clipped linear-threshold, softplus, and logistic sigmoid. 
We show that the result is robust to different timescales as well.
\begin{corollary}\longthmtitle{Robustness to heterogeneous timescales}\label{cor:timescales}
    Consider \(T\dot x=-Dx+\Phi(Wx+u)\) with \(D,T\in\mathbb D^n_+\) and componentwise FNE activation \(\Phi\).
    If \(W-D\in\mc{LDS}\), then for every \(T\in\mathbb D^n_+\) and every constant \(u\in\R^n\), the unique equilibrium is GES on \(\R^n\).
\end{corollary}
\begin{proof}
    Define \(\widetilde D=T^{-1}D\), \(\widetilde W=T^{-1}W\), \(\widetilde u=T^{-1}u\), and \(\widetilde\Phi(z)=T^{-1}\Phi(Tz)\).
    The system takes the form~\eqref{eq:FR}, and each \(\widetilde\phi_i(z)=\tau_i^{-1}\phi_i(\tau_i z)\) is FNE.
    Since \(\widetilde W-\widetilde D=T^{-1}(W-D)\), if \(\Lambda\) certifies \(W-D\), then \(T\Lambda\) certifies \(\widetilde W-\widetilde D\).
    Theorem~\ref{th:FR_main} applies.
\end{proof}
Note that the exponential rates are not uniform over the choice of timescale, and depend on \(T\) through \(T^{-1}D\) and the certificate \(T\Lambda\).

Returning to the result of Theorem~\ref{th:FR_main}, when the activation is specified, sharper rates or prefactors can sometimes be obtained directly.
\begin{remark}\longthmtitle{Activation-specific convergence estimates}
    For the identity activation \(\Phi(z)=z\), the error dynamics are \(\dot e=Ae\). 
    Thus LDS gives the sharper pair \(C=\sqrt{\kappa(\Lambda)}\), \(\alpha=\mu\). For a constant activation, \(\dot e=-De\), giving \(C=1\) and \(\alpha=d_{\min}\).

    More generally, if the activation is globally \(\ell\)-Lipschitz, the estimate \(\frac{\de}{\de t}\|e\|\le-(d_{\min}-\ell\|W\|)\|e\|\) gives \(C=1\) and \(\alpha=d_{\min}-\ell\|W\|\) whenever this rate is positive. 
    In particular, the standard logistic sigmoid has \(\ell=1/4\). This small-gain bound can improve the activation-uniform estimate, but it is an additional sufficient condition and is not implied by LDS.

    For a uniformly steep activation, \(|\phi_i(s)-\phi_i(r)|\ge\gamma|s-r|\) for all \(i,r,s\), with \(0<\gamma\le1\), the integral satisfies \(V_\Phi\le\|f_\textup{FR}\|_\Lambda^2/(2\gamma^2)\). 
    The exact dissipation identity yields the additional Lyapunov decay rate \(2\mu\gamma^2\), and hence the state rate \(\mu\gamma^2\), with prefactor
    \[C_\gamma=\frac{\sqrt{\lambda_{\max}(\Lambda)}(\|D\|+\|W\|)}{\gamma\sqrt{2c_b}},\]
    where \(c_b\) is as defined in the proof of Theorem~\ref{th:FR_main}. 
    This applies, for example, to leaky ReLU with a positive minimum slope; the identity case has the sharper direct prefactor above.
\end{remark}

\section{The $\tau$-LTN family: equilibria and stability}\label{sec:t-LTN}
To further expose the mechanisms behind the Lyapunov construction~\eqref{eq:FR_Lyap_int}, we specialize the treatment to linear-threshold networks (LTN) and introduce the \(\tau\)-LTN family, which was the primary object of interest in~\cite{RW-BS-DA:26}.
In the said work, we introduced a one-parameter family of LTNs to separate two mechanisms underlying the stability result: linear dissipation and saturation-induced switching; each limit admits a simple Lyapunov function, providing intuition behind the main constructed FR Lyapunov function.

The \(1\)-LTN or simply the linear-threshold network LTN is a particular case of an FR network with activation \((\Phi(x))_i= \phi_i(x_i) = [x_i]_0^1\) for each \(i\), that is
\begin{equation}\label{eq:LTN}\tag{LTN}
    \dot x = -Dx + [Wx + u]_0^1.
\end{equation}
Throughout this section, \(\X:=\prod_{i=1}^n[0,1/d_i]\) denotes the natural invariant state space of~\eqref{eq:LTN}. 

\begin{figure}
    \centering
    \includegraphics[width=1\linewidth]{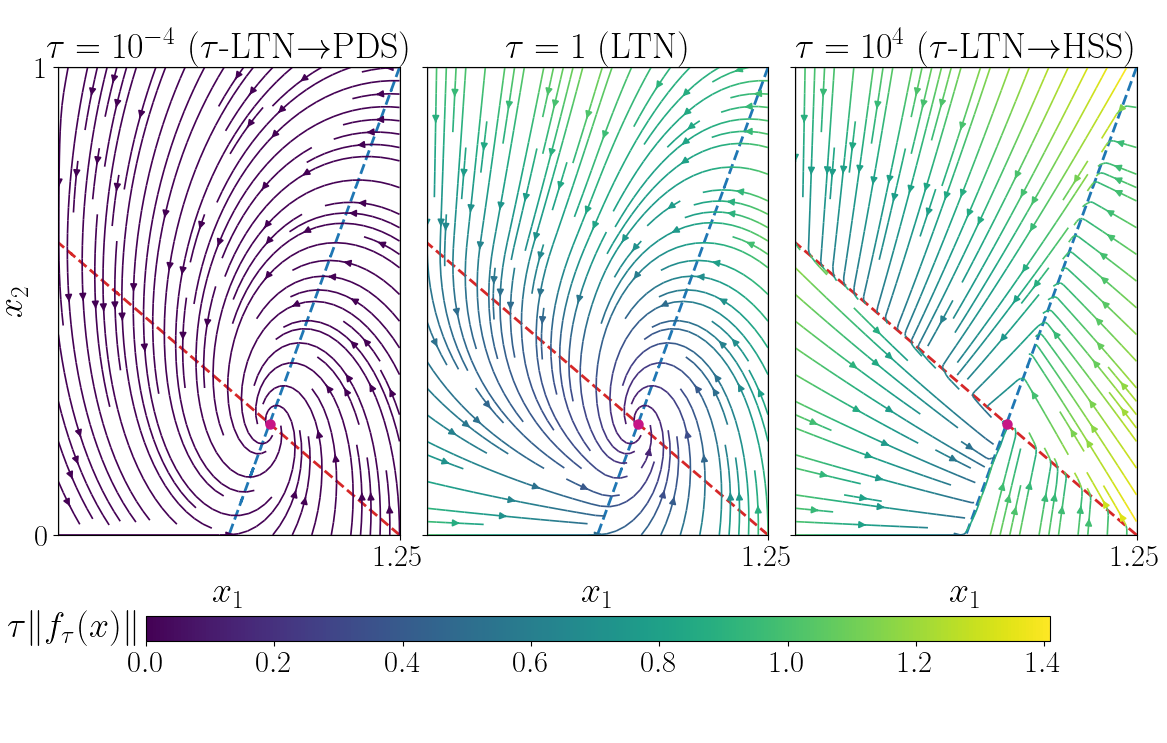}
    \caption{Vector fields for the LDS-preserving \(\tau\)-LTN family with \(W=[0.0,\,-1.6;\,1.6,\,0.0]\), \(D=\diag(0.8,1.0)\), and \(u=[1,-1]^\top\), so that \(A=W-D\in\mc{LDS}\) with certificate \(I_2\). The panels show \(\tau\in\{10^{-4},1,10^4\}\). The left panel approximates the projected fast-limit flow, the center panel is the canonical LTN, and the right panel approximates the switching geometry of the slow hard-selector limit. The violet marker denotes the common equilibrium; dashed lines denote \((Ax+u)_1=0\) and \((Ax+u)_2=0\). The color bar gives an indication of the value of \(\tau\|f_\tau(x)\|\). The hard-selector limit uses the rescaled field \(F_\tau=\tau f_\tau\) for analysis.}
    \label{fig:t-LTN_panels1}
\end{figure}

\begin{definition}[$\tau$-LTN family]\label{def:tLTN}
    Let \(\tau>0\) and define
    \begin{equation}\label{eq:t-LTN_field}
        x\mapsto f_\tau(x):=\frac1\tau\left(-Dx+[Dx+\tau(Ax+u)]_0^1\right),
    \end{equation}
    as the $\tau$-LTN map on \(\R^n\); \(\X\) is forward invariant for this field. 
    The $\tau$-LTN family of dynamics is given by
    \begin{equation}\label{eq:t-LTN}\tag{$\tau$-LTN}
         \dot x=f_\tau(x).
    \end{equation}
\end{definition}
After the constant time rescaling \(s=t/\tau\), each member is an LTN with synaptic matrix \(W_\tau=(1-\tau)D+\tau W\), the same leak matrix \(D\), and input \(\tau u\). We show below that all finite \(\tau>0\) share the same equilibrium set. In the limits \(\tau\to0^+\) and \(\tau\to\infty\), the vector fields converge pointwise to the vector field of a projected dynamical system (PDS) and, after the appropriate time scaling in the slow case, to a discontinuous field, respectively. When \(A\) is invertible, the Filippov regularization of the latter is a hard-selector differential inclusion (HSS). The PDS exposes the dissipative flow subject to the state constraint, whereas the HSS exposes the switching geometry induced by saturation. Figure~\ref{fig:t-LTN_panels1} illustrates these two limiting behaviors and the canonical \(\tau=1\) dynamics.

Notably, the $\tau$-LTN family is an LDS-preserving family, meaning that if $A=W-D\in\mathcal{LDS}$, then each member of the family is LDS.
\begin{lemma}[Preservation of LDS]
    \label{lem:LDS_preserved}
    For every \(\tau>0\), the member~\eqref{eq:t-LTN} is LDS if and only if \(A\in\mc LDS\).
\end{lemma}
\begin{proof}
After the time rescaling \(s=t/\tau\), the effective synaptic matrix of~\eqref{eq:t-LTN} is \(W_\tau=(1-\tau)D+\tau W\),
so \(W_\tau-D=\tau(W-D)=\tau A\), while the dissipation matrix remains the same.
Thus,
\[(W_\tau-D)^\top\Lambda+\Lambda(W_\tau-D) =
\tau(A^\top\Lambda+\Lambda A),\]
and thus for each \(\tau >0\) the diagonal Lyapunov inequality holds for \(W_\tau-D\) exactly when it holds for \(A\).
\end{proof}

Under \(A\in\mc{LDS}\), Proposition~\ref{prop:FR_uniq} gives a unique equilibrium point $x^\star\in\mathcal{X}$ for the $1$-LTN system. 
We now show that all members of the family have the same equilibria.

\begin{proposition}\longthmtitle{Common equilibrium set}
\label{prop:common_equilibria}
Consider the family~\eqref{eq:t-LTN} with \(D \in \mathbb D_+^n\), \(W \in \R^{n\times n}\).
Then,
\begin{enumerate}[(i)]
    \item the equilibria of the family are independent of \(\tau>0\).
    \item if \(A = W - D \in \mc LDS\), the family possesses a unique equilibrium.
\end{enumerate}
\end{proposition}

\begin{proof}
Every equilibrium satisfies \(Dx\in[0,1]^n\), so it lies in \(\X\). Let \(x\in\X\).
(i) The equilibrium condition \(f_\tau(x)=0\) is \(Dx=[Dx+\tau(Ax+u)]_0^1\).
Using the definition of the saturation function for each case, we get for \(i \in [n]\),
\begin{align}\label{eq:eq_cond_LTN}
    \begin{cases}
    (Ax+u)_i \le 0, & d_ix_i=0,\\
    (Ax+u)_i = 0, & 0<d_i x_i<1,\\
    (Ax+u)_i \ge 0, & d_i x_i=1.
    \end{cases}    
\end{align}
Observe that~\eqref{eq:eq_cond_LTN} does not depend on \(\tau\), which proves (i).
(ii) Assume \(A \in \mc LDS\). 
By Proposition~\ref{prop:FR_uniq}, the \(\tau=1\) member admits a unique equilibrium in \(\X\).
By (i), each member therefore also has a unique equilibrium in \(\X\).
\end{proof}

\begin{corollary}\longthmtitle{All-space GES of every finite \(\tau\)-LTN}\label{cor:tau_GES}
    If \(A=W-D\in\mathcal{LDS}\), then for every fixed \(\tau>0\), the common equilibrium of~\eqref{eq:t-LTN} is GES on \(\R^n\).  
    Let \(R=-\tfrac12(A^\top\Lambda+\Lambda A)\succ0\) and \(\mu=\lambda_{\min}(\Lambda^{-1/2}R\Lambda^{-1/2})\).
    Then, one admissible rate in the original time \(t\) is
    \[\alpha_\tau=\min\{\mu,d_{\min}/(2\tau)\}.\]
\end{corollary}
\begin{proof}
    In the time variable \(s=t/\tau\), the dynamics are \(\de x/\de s=-Dx+[W_\tau x+\tau u]_0^1\), with \(W_\tau-D=\tau A\). Lemma~\ref{lem:LDS_preserved} and Theorem~\ref{th:FR_main} give GES on \(\R^n\), with rate \(\min\{\tau\mu,d_{\min}/2\}\) in \(s\). Dividing that rate by \(\tau\) gives the displayed rate in \(t\). Every equilibrium necessarily lies in \(\X\), so Proposition~\ref{prop:common_equilibria} identifies it with the common equilibrium. The exponential prefactor may depend on \(\tau\).
\end{proof}

Before we study the asymptotic \(\tau\)-limits of the family, we cover some preliminary information.
\subsection{Endpoint Specific Preliminaries}
\subsubsection{Projected dynamical systems}
Here, we describe basic notions on projected dynamical systems following~\cite{PD-AN:93,AN-DZ:96}.
Let \(\X \subset \mathbb R^n\) be a closed convex polyhedron and let \(x, v \in \mathbb R^n\) be two vectors.
If \(x \in \mathcal X\), we define the tangent cone of \(\X\) at \(x\ \in \X\) as \(T_\X (x)\).
Intuitively, the tangent cone is the set of all directions that do not leave \(\X\), if one steps in their direction infinitesimally from \(x \in \X\).
Define the projection operator \(\Pi_\mathcal{X}: \mathbb R^n \times \mathbb R^n \rightrightarrows \mathbb R^n\) by
\begin{equation}\label{eq:projection_op}
    \Pi_\mathcal{X}(x, v) = \argmin{y\in T_\mathcal{X}(x)}{\lVert y - v\rVert^2}.
\end{equation}
Notice that the projection onto a closed convex cone (arising from the convexity of \(\X\)) is single-valued. 
For any vector field \(X:\mathbb R^n \rightarrow \mathbb R^n\), with slight abuse of notation, construct the following dynamical system that is a nonclassical ODE
\begin{equation}\label{eq:PDS_defn}
    \dot x = \Pi_\mathcal{X}(x, X(x)).
\end{equation}

We call~\eqref{eq:PDS_defn} a projected dynamical system (PDS).
Absolutely continuous forward solutions that satisfy~\eqref{eq:PDS_defn} a.e. in time exist and are unique for Lipschitz vector field \(X\) and convex polyhedron \(\X\)~\cite[Theorem 2]{PD-AN:93}.

\subsubsection{Discontinuous dynamical systems}
Here, we provide basic background on  discontinuous systems following the exposition of~\cite{JC:08} and results from~\cite{AFF:88}.
Consider the dynamics
\begin{equation}\label{eq:discontinuous_ode}
    \dot x = X(x)
\end{equation}
where \(X:\X \rightarrow \R^n\) is a (possibly discontinuous) piecewise continuous vector field and \(\X\subseteq \mathbb R^n\) is a convex polyhedron.
A Filippov solution of~\eqref{eq:discontinuous_ode} is an absolutely continuous function \(x:[0, \infty)\rightarrow \R^n\) that satisfies
\begin{equation}\label{eq:F[discontinuous_ode]}
    \dot x(t) \in \operatorname{F}[X] (x(t)), \qquad\text{for a.e.}\ t \geq 0
\end{equation}
where \(\operatorname{F}[X]:\R^n \rightarrow \mathfrak{B}(\R^n)\) is the Filippov regularization of \(X\) given by
\begin{equation}\label{eq:filippov_reg}
    \operatorname{F}[X](x) \coloneqq \bigcap_{\delta>0}\bigcap_{\mu(S)=0} \overline{\operatorname{co}}\{X(B(x, \delta)\setminus S)\}
\end{equation}
for all \(x \in \X\), where \(\overline{\operatorname{co}}\) is the convex closure of its argument, \(\mu\) is the Lebesgue measure, and \(B(x, \delta)\) represents the open ball centered at \(x\in \R^n\) with radius \(\delta>0\).
The intuition behind Filippov solutions is therefore to examine the immediate neighborhood of each point \(x\) and get a set of admissible trajectory directions.

Filippov solutions of~\eqref{eq:discontinuous_ode} exist if \(X\) is measurable and locally essentially bounded~\cite{AFF:88},~\cite[Proposition 3]{JC:08}.
Uniqueness of Filippov solutions, however, generally fails for piecewise continuous vector fields.
That does not prevent us from studying properties of trajectories, such as the stability of an equilibrium.
We attach the adjective ``strong'' to any property when we mean that all solutions starting from each initial condition satisfy it, whereas the adjective ``weak'' means a solution from each initial condition satisfies it.

\subsection{Fast limit: projected dynamical system}
Here we study the global stability properties of the fast limit of the $\tau$-LTN family.
Define the projected dynamical system (PDS) with \(x \in \X\) as
\begin{equation}\label{eq:PDS}\tag{PDS}
\dot x=\Pi_{\X}(x,Ax+u).
\end{equation}
Because \(\X\) is closed and convex, and \(Ax + u\) is Lipschitz in \(x\), for a given initial condition,~\eqref{eq:PDS} admits a unique and absolutely continuous trajectory satisfying~\eqref{eq:PDS} a.e. in time~\cite{AN-DZ:96}.

\begin{lemma}[Explicit form of the projection on \(\X\)]
\label{lem:projection_formula}
For every \(x\in\X\), \(v\in\R^n\), and each \(i \in [n]\),
\begin{equation}\label{eq:project_explicit}
    \Pi_{\X}(x,v)_i=
    \begin{cases}
    (v_i)_+, & d_ix_i=0,\\
    v_i, & 0<d_i x_i<1,\\
    -(v_i)_-, & d_i x_i=1.
    \end{cases}
\end{equation}
\end{lemma}
\begin{proof}
Notice that for any \(x\in\X\), the tangent cone is \(T_{\X}(x)=\prod_{i=1}^n K_i(x_i)\), where, for each \(i \in [n]\),
\[
K_i(x_i)=
\begin{cases}
[0,\infty), & d_ix_i=0,\\
\R, & 0<d_i x_i<1,\\
(-\infty,0], & d_i x_i=1.
\end{cases}
\]
The tangent cone is a Cartesian product of intervals, so the projection as defined in~\eqref{eq:projection_op} is coordinatewise. The projection of \(v_i\) onto \(\R\), \([0,\infty)\), and \((-\infty,0]\) gives exactly~\eqref{eq:project_explicit}.
\end{proof}

System~\eqref{eq:PDS} is affine in the interior of \(\X\); at the boundary, the projection removes outward-pointing components of the affine drift.
We next prove that the~\eqref{eq:PDS} is indeed the pointwise fast limit of~\eqref{eq:t-LTN} as \(\tau \to 0^+\).

\begin{proposition}[Fast limit of $\tau$-LTN is a PDS]
\label{prop:fast_limit}
For every \(x\in\X\),
\[\lim_{\tau\to 0^+} f_\tau(x)=\Pi_{\X}(x,Ax+u).\]
Hence~\eqref{eq:t-LTN} converges pointwise to~\eqref{eq:PDS} as \(\tau\to0^+\).
\end{proposition}
\begin{proof}
    For any \(x\in\X\), consider an arbitrary component $i$ and let \(y_i=d_i x_i\in[0,1]\) and \(g_i=(Ax+u)_i\). 
    Then \(f_{\tau,i}(x) \coloneqq (f_{\tau}(x))_i=(1/\tau)\left(-y_i+[y_i+\tau g_i]_0^1\right)\).
    We proceed case by case.
    If \(0<y_i<1\), then \(f_{\tau,i}(x)\to g_i\); 
    if \(y_i=0\), then \(f_{\tau,i}(x)\to(g_i)_+\); 
    if \(y_i=1\), then \(f_{\tau,i}(x)\to -(g_i)_-\), each for \(\tau \to 0^+\).
    By Lemma~\ref{lem:projection_formula}, this is exactly \(\Pi_{\X}(x,Ax+u)_i\).
\end{proof}

Next, we show that~\eqref{eq:PDS} and~\eqref{eq:t-LTN} share equilibria.
\begin{proposition}\longthmtitle{PDS and LTN have the same equilibria}
    \label{prop:PDS_LTN_same_eq}
    A point \(x^\star\in\X\) is an equilibrium of~\eqref{eq:PDS} if and only if it is an equilibrium of~\eqref{eq:LTN}.
\end{proposition}
\begin{proof}
    Notice that the equilibrium conditions on the explicit PDS dynamics (substituting \(v = Ax + u\)) in Lemma~\ref{lem:projection_formula} is exactly~\eqref{eq:eq_cond_LTN}, the equilibrium condition for~\eqref{eq:t-LTN}, of which~\eqref{eq:LTN} is a member.
\end{proof}

Propositions~\ref{prop:fast_limit} and~\ref{prop:PDS_LTN_same_eq} explain the relevance of~\eqref{eq:PDS} to~\eqref{eq:t-LTN}.
Recall that, under the LDS condition, LTN (and therefore PDS) has a unique equilibrium.
We next prove the GES of the unique equilibrium~\(x^\star\) of~\eqref{eq:PDS} under the LDS condition.

\begin{theorem}\longthmtitle{GES of the fast PDS limit under LDS}\label{thm:PDS_GES}
    Assume \(A\in\mc LDS\) with diagonal certificate \(\Lambda \succ 0\). 
    Then~\eqref{eq:PDS} has a unique equilibrium \(x^\star\in\X\), and for each initial condition \(x(0) \in \X\), for all \(t\geq0\)
    \[\lVert x(t)-x^\star\rVert_{\Lambda}\le \mathrm{e}^{-\mu t} \lVert x(0)-x^\star\rVert_{\Lambda},\]
    for some \(\mu>0\). 
    Thus \(x^\star\) is GES with respect to \(\X\).
\end{theorem}
\begin{proof}
    By Propositions~\ref{prop:common_equilibria} and~\ref{prop:PDS_LTN_same_eq},~\eqref{eq:PDS} has a unique equilibrium \(x^\star\in\X\).
    Since \(A\in\mc LDS\), there exists a diagonal \(\Lambda=\diag(\lambda_1,\dots,\lambda_n)\succ0\) such that
    \(A^\top\Lambda+\Lambda A\prec0\).
    Thus for \(\mu = -\frac12\,\lambda_{\max}\left(\Lambda^{-1/2}(A^\top\Lambda+\Lambda A)\Lambda^{-1/2}\right)\) it holds that
    \begin{equation}\label{eq:LDS_mu_fast}
        z^\top(A^\top\Lambda+\Lambda A)z
        \le -2\mu\, z^\top\Lambda z ,
        \quad \forall z\in\R^n.
    \end{equation}

    Let \(x:[0,\infty) \rightarrow \X\) be any absolutely continuous solution of~\eqref{eq:PDS} and define
    \begin{equation}\label{eq:fast_Lyap}
        V_\Lambda(x)=\frac12 \lVert x-x^\star\rVert_\Lambda^2
    \end{equation}
    Set \(z=x-x^\star\) and \(v=Ax+u\).
    Then, for a.e.\ \(t\), \(\dot V_\Lambda(t)=z^\top \Lambda\dot x(t)\).
    Lemma~\ref{lem:projection_formula} gives the exact expressions for \(\dot x_i\).
    In each case, \(z_i\dot x_i\le z_i v_i\):
    in the interior of \(\X\), equality holds; 
    if \(d_ix_i=0\), then \(z_i=-x_i^\star\le0\) and \((v_i)_+\ge v_i\), so \(z_i(v_i)_+\le z_i v_i\);
    if \(d_i x_i=1\), then \(z_i=1/d_i-x_i^\star\ge0\) and \(-(v_i)_-\le v_i\). 
    Thus \(z_i\dot x_i\le z_i v_i\). Weighting each inequality by \(\lambda_i>0\) and adding up, \(z^\top \Lambda \dot x \leq z^\top \Lambda v\). 
    Therefore
    \[\dot V_\Lambda \le z^\top\Lambda(Ax+u) = z^\top\Lambda A z+z^\top\Lambda(Ax^\star+u).\]
    Now \(x^\star\) is the equilibrium, so by Proposition~\ref{prop:PDS_LTN_same_eq}, \(x^\star\) satisfies~\eqref{eq:eq_cond_LTN}.
    Since \(x\in\X\), it follows in every coordinate that \(z_i(Ax^\star+u)_i \le 0\) and subsequently \(z^\top\Lambda(Ax^\star+u) \le 0\).
    Using~\eqref{eq:LDS_mu_fast},
    \[\dot V_\Lambda\le z^\top\Lambda A z = \frac12 z^\top(A^\top\Lambda+\Lambda A)z \le -\mu \lVert z\rVert_\Lambda^2=-2\mu V.\]
    Gr\"onwall's inequality~\cite{HK:02} yields \(V(t)\le \mathrm{e}^{-2\mu t}V_\Lambda(0)\), i.e.,
    \[\lVert x(t)-x^\star\rVert _\Lambda\le \mathrm{e}^{-\mu t}\lVert x(0)-x^\star\rVert_\Lambda,\]
    which proves GES.
\end{proof}

Theorem~\ref{thm:PDS_GES} establishes that the unique equilibrium of the PDS is GES with respect to \(\X\). 
An alternative derivation follows after the diagonal change of variables \(y=\Lambda^{1/2}x\). 
Since \(\X\) is a box, \(\Lambda^{1/2}\Pi_\X(x,v)=\Pi_{\Lambda^{1/2}\X}(\Lambda^{1/2}x,\Lambda^{1/2}v)\), and~\eqref{eq:LDS_mu_fast} makes the negative transformed drift globally \(\mu\)-strongly monotone in the Euclidean metric. 
This places the transformed system in the strong-monotonicity framework of~\cite{DZ-AN:95}. We retain the direct proof because it makes the Lyapunov function~\eqref{eq:fast_Lyap} explicit.
The fast limit isolates the dissipative mechanism associated with the LDS condition and thereby clarifies one component of the LTN stability proved in Theorem~\ref{th:FR_main}.
While the quadratic Lyapunov function~\eqref{eq:fast_Lyap} captures the stability of the PDS limit, it need not be a Lyapunov function for finite members of the \(\tau\)-LTN family. 
Pointwise convergence of the vector fields alone does not transfer its Lyapunov inequality to small positive \(\tau\).

\subsection{Slow limit: hard-selector inclusion}

Here we study the global stability properties of the slow limit of the $\tau$-LTN family.
Throughout this subsection, we use the slow timescale \(s=t/\tau\) and write \((\cdot)'=\tfrac{\de(\cdot)}{\de s}\).
The time-rescaled family is \(x'=F_\tau(x)\), where
\begin{equation}\label{eq:t-LTN_slow}
    F_\tau(x)=-Dx+[Dx+\tau(Ax+u)]_0^1.
\end{equation}
Its hard-selector system (HSS) is the inclusion
\begin{equation}\label{eq:HSS}\tag{HSS}
    x'\in-Dx+\mc H(Ax+u)=:\mc F(x),
\end{equation}
where \(\mc H\) is defined in~\eqref{eq:hard_sel_cvx}.
When \(A\) is invertible, as under LDS, this inclusion is the Filippov regularization of the pointwise slow limit.

\begin{proposition}\longthmtitle{HSS is the Filippov regularization of the rescaled slow limit}
    \label{prop:t-LTN_to_slow_limit}
    Define \(F_\infty:\R^n\to\R^n\) componentwise by
    \begin{equation}\label{eq:slow_pointwise}
        (F_\infty(x))_i=
        \begin{cases}
            -d_ix_i, & (Ax+u)_i<0,\\
            -d_ix_i+[d_ix_i]_0^1, & (Ax+u)_i=0,\\
            1-d_ix_i, & (Ax+u)_i>0.
        \end{cases}
    \end{equation}
    The following hold:
    \begin{enumerate}[(i)]
        \item \(F_\tau(x)\to F_\infty(x)\) as \(\tau\to\infty\) for every \(x\in\R^n\).
        \item For every \(A\), \(\operatorname{F}[F_\infty](x)\subseteq\mc F(x)\) for all \(x\in\R^n\), with equality if \(\det A\ne0\). Filippov regularization is taken in the ambient space \(\R^n\).
    \end{enumerate}
    On \(\X\), the middle case of~\eqref{eq:slow_pointwise} equals zero.
\end{proposition}
\begin{proof}
    Part~(i) follows directly by fixing the sign of each \((Ax+u)_i\).
    For~(ii), write \(g=Ax+u\). Continuity of the nonzero components of \(g\), together with \(F_\infty(y)\in-Dy+[0,1]^n\), gives
    \(\operatorname{F}[F_\infty](x)\subseteq-Dx+\mc H(g)\).
    If \(\det A\ne0\), take any vertex \(\sigma\) of \(\mc H(g)\) and put \(h=A^{-1}(2\sigma-\mathbf1)\).
    At \(y_t=x+th\), every component of \(Ay_t+u\) has the strict sign prescribed by \(\sigma\) for \(t>0\), and
    \[F_\infty(y_t)=-Dy_t+\sigma\longrightarrow-Dx+\sigma.\]
    The same sign pattern holds on open neighborhoods of \(y_t\). Removing any null set therefore preserves points approaching \(x\) with this limiting field value.
    Thus every vertex of \(-Dx+\mc H(g)\) belongs to \(\operatorname{F}[F_\infty](x)\); convexity gives the reverse inclusion.
\end{proof}

\begin{remark}
    Invertibility is used only for the reverse inclusion. For example, if \(A=[1,\,0;\,1,\,0]\) and \(u=0\), then
    \(\operatorname{F}[F_\infty](0)=\operatorname{co}\{(0,0),(1,1)\}\), whereas \(\mc H(0)=[0,1]^2\).
\end{remark}

\begin{proposition}\longthmtitle{Existence and strong forward invariance}
    \label{prop:slow_existence_invariance}
    For every $x(0)\in\X$, the inclusion~\eqref{eq:HSS} admits global absolutely continuous solutions, and $\X$ is strongly forward invariant for all such solutions. If $\det A\ne0$, these are precisely the Filippov solutions of $x'=F_\infty(x)$.
\end{proposition}
\begin{proof}
    The map $\mc F(x)=-Dx+\mc H(Ax+u)$ is upper semicontinuous with nonempty, compact, convex values and has linear growth. Hence standard differential-inclusion existence results give global absolutely continuous solutions.
    For invariance, let $x$ be any such solution and write $x'=-Dx+\sigma$ with $\sigma(s)\in[0,1]^n$ a.e. Then
    \[x_i(s)=\mathrm e^{-d_i s}x_i(0)+\int_0^s\mathrm e^{-d_i(s-r)}\sigma_i(r)\,\de r\in[0,d_i^{-1}]\]
    whenever $x(0)\in\X$. Thus $\X$ is strongly forward invariant. The final assertion follows from Proposition~\ref{prop:t-LTN_to_slow_limit}.
\end{proof}
Hereafter, a solution of~\eqref{eq:HSS} means a locally absolutely continuous curve satisfying the inclusion a.e.; all stability statements concern every such solution, without assuming uniqueness of trajectories.

\begin{proposition}\longthmtitle{HSS and LTN have the same equilibria}
    \label{prop:HSS_equilibria}
    The HSS, every finite \(\tau\)-LTN, and the PDS have the same equilibria.
    If \(A\in\mc{LDS}\), the common equilibrium exists and is unique.
\end{proposition}
\begin{proof}
    The HSS equilibrium condition is \(Dx\in\mc H(Ax+u)\), which forces \(x\in\X\) and is exactly~\eqref{eq:eq_cond_LTN}.
    Propositions~\ref{prop:common_equilibria} and~\ref{prop:PDS_LTN_same_eq} identify the common equilibrium set; Proposition~\ref{prop:common_equilibria} also gives existence and uniqueness under LDS.
\end{proof}

Assume \(A\in\mc{LDS}\), let \(x^\star\) be the common equilibrium, and choose a diagonal certificate \(\Lambda\succ0\).
Define
\begin{equation}\label{eq:Vslow_def}
    V_\infty(x):=\max_{\zeta\in\{0,1\}^n}(Ax+u)^\top\Lambda(\zeta-Dx).
\end{equation}
\begin{proposition}\longthmtitle{Slow-limit Lyapunov function}
\label{prop:Vslow_properties}
Writing \(g=Ax+u\), with \(r_+=\max\{r,0\}\) and \(r_-=\max\{-r,0\}\), the following hold:
\begin{enumerate}[(i)]
    \item For every \(x\in\R^n\),
    \begin{align*}
        V_\infty(x)
        &=\sum_i\lambda_i\bigl((g_i)_+(1-d_ix_i)+(g_i)_-d_ix_i\bigr)\\
        &=\sum_i\lambda_i\bigl((g_i)_+-d_ix_i g_i\bigr).
    \end{align*}
    \item \(V_\infty\) is locally Lipschitz on \(\R^n\), globally Lipschitz on \(\X\), and nonnegative on \(\X\).
    \item For \(x\in\X\), \(V_\infty(x)=0\) if and only if \(x=x^\star\).
\end{enumerate}
\end{proposition}
\begin{proof}
    Maximizing each coordinate in~\eqref{eq:Vslow_def} gives~(i).
    The displayed formulas give Lipschitzness. On \(\X\), their summands are nonnegative and vanish exactly under~\eqref{eq:eq_cond_LTN}; Proposition~\ref{prop:HSS_equilibria} then gives~(iii).
\end{proof}

The Lyapunov function $V_\infty$ is the slow-limit counterpart of the general FR Lyapunov function~\eqref{eq:FR_Lyap_int}. Recall that the clipped activation $\phi(z)=[z]_0^1$ has convex primitive
\[\psi(z)=\tfrac12(z_+)^2-\tfrac12((z-1)_+)^2,\qquad \psi^*(y)=\tfrac12y^2+\iota_{[0,1]}(y).\]
Here $\iota_{[0,1]}$ is the convex indicator, equal to zero on $[0,1]$ and $+\infty$ otherwise. Writing $g(x)=Ax+u$, $y=Dx$, and $W_\tau=D+\tau A$, $u_\tau=\tau u$, the associated FR Lyapunov function takes the form
\[V_{\Phi,\tau}(x)=\sum_{i=1}^n\lambda_i\bigl[\psi(y_i+\tau g_i(x))+\psi^*(y_i)-(y_i+\tau g_i(x))y_i\bigr].\]
For each $x\in\X$, the rescaled primitive satisfies
\[\lim_{\tau\to\infty}\tau^{-1}\psi(y_i+\tau g_i(x))=(g_i(x))_+.\]
The limiting convex potential is $\psi_\infty(z)=z_+$, with $\psi_\infty^*=\iota_{[0,1]}$ and $\partial\psi_\infty= h$ in the scalar case, whose Cartesian product is \(\mc H\). 
Consequently,
\[\lim_{\tau\to\infty}\tau^{-1}V_{\Phi,\tau}(x)=V_\infty(x),\qquad x\in\X,\]
where
\[V_\infty(x)=\sum_{i=1}^n\lambda_i\bigl[\psi_\infty(g_i(x))+\psi_\infty^*(d_ix_i)-g_i(x)d_ix_i\bigr].\]
Thus $V_\infty$ retains the Fenchel-Young gap structure of the general FR Lyapunov function and arises naturally as its singular limit.

We now prove exponential stability for every fixed input, including degenerate boundary equilibria, with an input-dependent prefactor.
\begin{theorem}\longthmtitle{Strong GES of the slow-selector limit under LDS}
\label{thm:slow_GES}\label{thm:slow_GAS}
Assume \(A\in\mc{LDS}\) and let \(d_{\min}=\min_i d_i\).
Along every solution of~\eqref{eq:HSS} from \(\X\),
\begin{equation}\label{eq:slowLyapunov-decay}
    V_\infty(x(s_2))\le\mathrm e^{-d_{\min}(s_2-s_1)}V_\infty(x(s_1)),\qquad 0\le s_1\le s_2.
\end{equation}
Moreover, for every fixed \(u\in\R^n\), there is \(C=C(A,D,u)\ge1\), independent of the initial condition and the solution, such that
\[\|x(s)-x^\star\|\le C\,\mathrm e^{-d_{\min}s/2}\|x(0)-x^\star\|,\qquad s\ge0.\]
Thus \(x^\star\) is strongly GES relative to \(\X\).
\end{theorem}
\begin{proof}
    Write \(d=d_{\min}\), \(g=Ax+u\), \(v=x'\), and choose \(a>0\) such that \(z^\top\Lambda Az\le-a\|z\|^2\) for every \(z\).
    The positive-part chain rule, using \(g_i'=0\) a.e. on \(\{g_i=0\}\), gives
    \[V_\infty'=v^\top\Lambda Av-\sum_i d_i\lambda_i g_i v_i
        \le-a\|v\|^2-dV_\infty,\]
    since each \(\lambda_i g_i v_i\ge0\) and their sum is \(V_\infty\).
    This proves~\eqref{eq:slowLyapunov-decay} and, by Proposition~\ref{prop:Vslow_properties} and compactness of \(\X\), strong GAS.
    Near a degenerate equilibrium, \(V_\infty\) can have degree-one terms, so this decay alone need not yield an estimate linear in the initial error. We separate these terms from a quadratic energy below.
    
    Set \(z=x-x^\star\), \(q=Dx^\star\), and \(g^\star=Ax^\star+u\).
    Monotonicity of the coordinate selectors, weighted by \(\Lambda D^{-1}\), gives
    \[0\le(Az)^\top\Lambda D^{-1}(v+Dz)
        \le-a\|z\|^2+(Az)^\top\Lambda D^{-1}v.\]
    Consequently, \(\|z\|\le k\|v\|\), where \(k=\|A^\top\Lambda D^{-1}\|/a\).
    Define the fixed rectangle \(\mc B=\mc H(g^\star)-q\), the diagonal matrix \(G=\diag(g^\star)\), and the gap
    \[L(z)=\max_{b\in\mc B}(Az)^\top\Lambda b\ge0.\]
    Put \(Z=\{i:g_i^\star=0\}\) and, if \(Z^c\ne\varnothing\), \(\gamma=\min_{i\notin Z}|g_i^\star|>0\).
    Every maximizer \(h\) with \(L>0\) has a coordinate equal to a nonzero endpoint of its fixed interval. Thus \(\|h\|\ge\kappa>0\) for a fixed \(\kappa\); if \(\mc B=\{0\}\), take \(\kappa=1\).
    Choose \(\delta>0\) so that \(\|A\|\delta<\gamma\) when \(Z^c\ne\varnothing\), and \(\|\Lambda AD\|\delta\le a\kappa/2\).
    The first condition preserves the signs of the nonzero coordinates of \(g^\star\). Hence, for feasible \(\|z\|<\delta\),
    \[z'=-Dz+h,\qquad h\in\operatorname*{arg\,max}_{b\in\mc B}(Az)^\top\Lambda b,\qquad Gh=0.\]
    With \(Q(z)=-z^\top\Lambda DAz\) and \(\ell(z)=-(g^\star)^\top\Lambda Dz\), the exact local decomposition is \(V_\infty(x^\star+z)=\ell(z)+L(z)+Q(z)\).
    The support-function chain rule gives
    \[L'=h^\top\Lambda A(h-Dz)
        \le-a\|h\|^2+\|\Lambda AD\|\|h\|\|z\|.\]
    The second condition on \(\delta\) therefore gives \(L'\le-a\kappa^2/2\) whenever \(L>0\).
    By GAS, all sufficiently small initial errors stay in this neighborhood. Nonnegativity and absolute continuity imply that \(L\) reaches zero and stays zero, at a time
    \[0\le s_0\le c_0\|z(0)\|.\]
    Bounded velocities then give \(\|z(s)\|\le c_1\|z(0)\|\) for \(0\le s\le s_0\).
    If \(L(z(0))=0\), take \(s_0=0\).
    
    For \(s\ge s_0\), write \(Q=\sum_iQ_i\), where \(Q_i=-\lambda_i d_i z_i(Az)_i\).
    Every coordinate contribution to \(L\) is nonnegative, so zero gap gives \((Az)_i h_i=0\) for every \(i\).
    For \(i\in Z\), if \(0<q_i<1\), zero gap forces \((Az)_i=0\); if \(q_i=0\), it gives \((Az)_i\le0\), while feasibility gives \(z_i\ge0\); if \(q_i=1\), it gives \((Az)_i\ge0\) and \(z_i\le0\).
    Thus \(Q_i\ge0\) on \(Z\).
    Using \(Dz=h-v\), \(h^\top\Lambda Av=L'=0\) a.e., and \((Az)_i h_i=0\), we obtain
    \begin{align*}
        Q'&=-v^\top\Lambda DAz-z^\top\Lambda DAv\\
          &=(v-h)^\top\Lambda Av-v^\top\Lambda DAz\\
          &=v^\top\Lambda Av-\sum_i d_iQ_i.
    \end{align*}
    Writing \(d_+=\max_i d_i\), if \(Z^c\ne\varnothing\), then \(\|z_{Z^c}\|\le\|Gz\|/\gamma\), so we may take
    \[b_0=\frac{(d_+-d)\|\Lambda\|\|A\|}{\gamma},\qquad b_1=d_+b_0.\]
    If \(Z^c=\varnothing\), take \(b_0=b_1=0\).
    The nonnegative terms on \(Z\) and these bounds on the remaining terms give
    \begin{align*}
        Q&=-d z^\top\Lambda Az-\sum_i\lambda_i(d_i-d)z_i(Az)_i\\
         &\ge da\|z\|^2-b_0\|z\|\|Gz\|,\\
        Q'+dQ&=v^\top\Lambda Av+\sum_i(d-d_i)Q_i\\
         &\le-a\|v\|^2+b_1\|z\|\|Gz\|.
    \end{align*}
    In particular, both cross terms disappear when \(D=dI\).
    Since \((Gz)'=-D(Gz)\), choose
    \[P(z)=Q(z)+\beta\|Gz\|^2,\qquad
        \beta>\max\left\{\frac{b_0^2}{2da},\frac{b_1^2k^2}{4ad}\right\}.\]
    Young's inequality and \(\|z\|\le k\|v\|\) give, on the feasible zero-gap set,
    \[\frac{da}{2}\|z\|^2\le P(z)\le p_+\|z\|^2,\qquad P'\le-dP\]
    for some \(p_+>0\).
    Thus the state decays with rate \(d/2\) after \(s_0\).
    Combining this with the initial-layer bound and \(s_0\le c_0\|z(0)\|\le c_0r_0\), for a fixed local radius \(r_0\), proves local exponential stability with that rate.
    Finally,~\eqref{eq:slowLyapunov-decay} and compactness give a uniform entry time into the local neighborhood for the fixed input. A bounded transient for initial errors at least \(r_0\) then extends the same rate to all of \(\X\).
\end{proof}

\begin{remark}[Sharper rate under strict complementarity]
    \label{rem:strict_comp}
    Suppose the equilibrium is strictly complementary, meaning that \(d_ix_i^\star=0\) implies \((Ax^\star+u)_i<0\), and \(d_ix_i^\star=1\) implies \((Ax^\star+u)_i>0\). 
    Then the state convergence rate in Theorem~\ref{thm:slow_GES} improves to \(d_{\min}\): there is \(C'=C'(A,D,u)\ge1\) such that \(\|x(s)-x^\star\|\le C'\mathrm e^{-d_{\min}s}\|x(0)-x^\star\|\) along every solution of~\eqref{eq:HSS} from \(\X\).
    The key step is a linear lower bound on \(V_\infty\) near \(x^\star\), which can fail at degenerate boundary coordinates; see Appendix~\ref{app:strict_comp}.
\end{remark}

We have established that the slow endpoint possesses a strongly GES equilibrium for every constant input under LDS, including degenerate equilibria. 
Under strict complementarity, the certified convergence rate improves to $d_{\min}$.

Together, the fast and slow endpoints isolate the two core dynamical mechanisms of FR systems: linear dissipation and constraint-driven switching, whose combination inspired the FR Lyapunov function~\eqref{eq:FR_Lyap_int} introduced in Section~\ref{sec:FR_stab}. In particular, GES of the canonical~\eqref{eq:LTN} follows from Theorem~\ref{th:FR_main} as the special case $\Phi(\cdot)=[\cdot]_0^1$.

\begin{figure*}[h!]
    \centering
    \includegraphics[width=\textwidth]{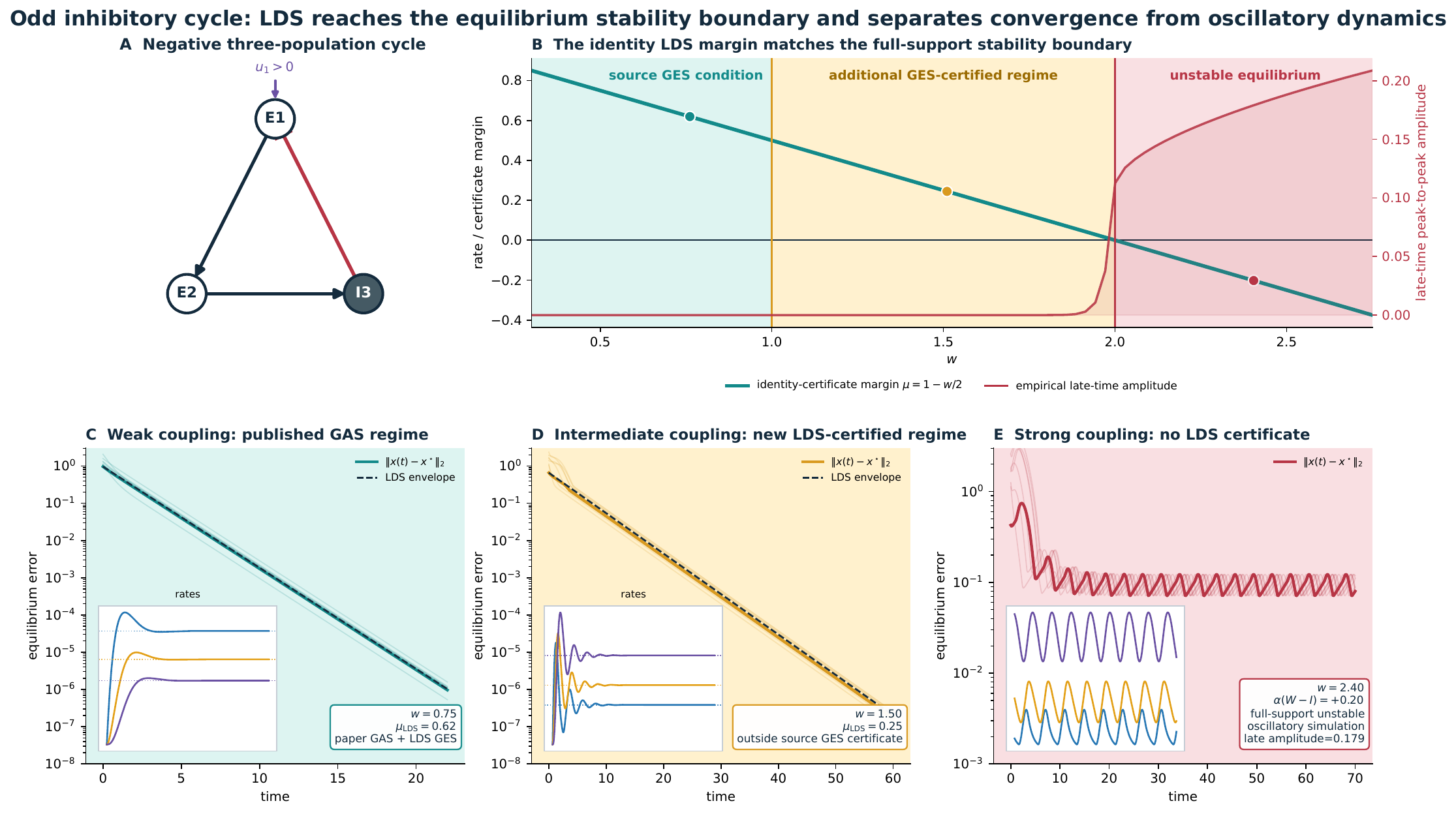}
    \caption{Homogeneous three-population negative cycle adapted from Zang et al.~\cite{ZJ-LS-HP:24}. \textbf{A:} Directed cycle with two excitatory connections and one inhibitory connection. \textbf{B:} Identity-certificate margin \(\mu_{\rm LDS}=1-w/2\), spectral stability boundary, and late-time numerical amplitude. The published result gives GAS for \(0<w<1\) and local asymptotic stability for \(0<w<2\). LDS certifies GES on \(\R^3\) for \(0<w<2\). The source guarantee in panels B and D is GAS. \textbf{C,D:} Representative convergent trajectories inside the published and additional LDS-certified regimes. \textbf{E:} A strong-coupling case with non-Hurwitz \(A\), for which no LDS certificate can exist and the simulated trajectories display persistent oscillatory activity.}
    \label{fig:zang_lds}
\end{figure*}

\section{Neuroscience case studies}\label{sec:case_studies}
{ \subsection{Threshold-linear inhibitory cycles}
\label{subsec:zang_numerics}

Zang et al.~\cite{ZJ-LS-HP:24} study the structural conditions
under which directed cycles of excitatory and inhibitory neural populations
can generate oscillations. Their population model is the ReLU network
\begin{equation}
    \dot x=-x+[Wx+u]_+,
    \label{eq:zang_tln}
\end{equation}
where the sign of each outgoing connection is determined by whether its source
population is excitatory or inhibitory. For a single directed cycle, their
analysis shows that an odd number of inhibitory connections and sufficiently
strong coupling are necessary for oscillatory behavior. Conversely, their
weak-coupling condition guarantees the existence of a unique globally
asymptotically stable equilibrium.

We consider the homogeneous three-population negative cycle (with \(w>0\))
\begin{equation}
    W(w)=
    \begin{bmatrix}
        0 & 0 & -w\\
        w & 0 & 0\\
        0 & w & 0
    \end{bmatrix},
    \qquad
    u=
    \begin{bmatrix}
        1\\0\\0
    \end{bmatrix},
    \label{eq:zang_matrix}
\end{equation}
which contains two excitatory connections and one inhibitory connection. For this specialization, the sufficient weak-coupling condition in~\cite[Remark 2]{ZJ-LS-HP:24} reduces to \(w<1\). In our notation, \(D=I_3\), \(\Phi=[\,\cdot\,]_+\), and
\begin{equation}
    A(w)=W(w)-I_3.
\end{equation}
The ReLU activation satisfies Assumption~\ref{as:activation}, and the identity
matrix is a diagonal Lyapunov certificate satisfying
\begin{equation}
    A(w)^\top+A(w)
    \preceq
    -2\left(1-\frac{w}{2}\right)I_3.
    \label{eq:zang_lds_margin}
\end{equation}
Consequently,
\begin{equation}
    \mu_{\rm LDS}(w)=1-\frac{w}{2},
\end{equation}
and Theorem~\ref{th:FR_main} certifies a unique equilibrium that is GES on \(\R^3\) for every \(0<w<2\).
The LDS certificate therefore extends the source paper's weak-coupling guarantee from $0<w<1$ to the entire interval $0<w<2$.
For this homogeneous cycle, $w=2$ is also the point at which the
full-support equilibrium loses linear stability, since
\begin{equation}
    \alpha(A(w))=\frac{w}{2}-1.
\end{equation}
Thus, in this example, the LDS boundary coincides with the local stability
boundary of the full-support equilibrium.

Figure~\ref{fig:zang_lds} summarizes this comparison. Panel~A displays the signed cycle motif. 
Panel~B plots the exact LDS margin and the late-time numerical oscillation amplitude. 
The spectral abscissa is the negative of this margin, so its zero marks the same boundary. The interval $0<w<1$ is covered by both the source paper's weak-coupling result and our certificate, whereas $1\leq w<2$ is an additional regime certified by LDS. 
Panels~C-E show representative trajectories at $w=0.75$, $w=1.50$, and $w=2.40$, respectively.
All simulated trajectories converge for the first two parameter values; global convergence in those regimes follows from the LDS certificate rather than from the finite trajectory sample. 
The point \(w=1.50\) lies outside the source paper's weak-coupling sufficient region. For $w=2.40$, $A(w)$ is not Hurwitz and hence cannot be LDS; the simulated trajectories exhibit persistent oscillatory activity, consistently with the strong-coupling mechanism identified by Zang et al. The simulations outside the certified region are illustrative and are not used as a proof of the existence of a periodic orbit.
}

\begin{figure*}[h!]
    \centering
    \includegraphics[width=\textwidth]{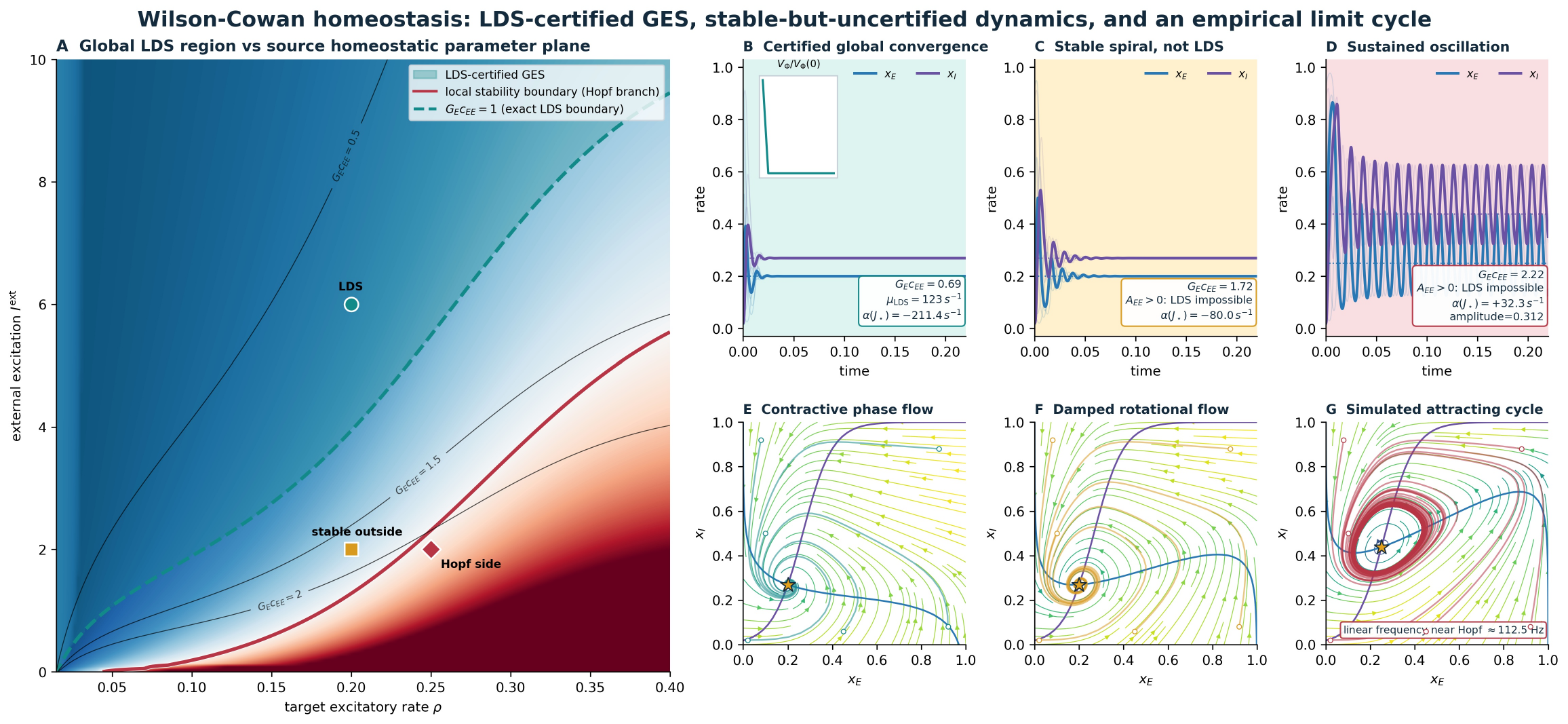}
    \caption{Homeostatic Wilson-Cowan model of P\'ascoa dos Santos and Verschure~\cite{PSF-VPF:25}. \textbf{A:} Local spectral abscissa of the homeostatically imposed equilibrium over the \((\rho,I^{\rm ext})\) plane. The shaded set is the LDS-certified GES region, the dashed curve is the exact LDS boundary \(G_Ec_{EE}=1\), and the solid curve is the local Hopf boundary. The points in phase plane are colorcoded to match the respective convergence (B-D) and dynamics plots (E-F). \textbf{B,E:} Time traces and phase portrait in an LDS-certified regime; the inset reports the normalized \(V_\Phi\). \textbf{C,F:} A locally stable spiral outside the LDS class. \textbf{D,G:} A point beyond the Hopf boundary with persistent simulated oscillations. The comparison distinguishes the input-independent global LDS certificate from equilibrium-dependent local stability.} 
    \label{fig:pascoa_lds}
\end{figure*}

{ \subsection{Homeostatic Wilson-Cowan dynamics}
\label{subsec:pascoa_numerics}

P\'ascoa dos Santos and Verschure~\cite{PSF-VPF:25} investigate how
different mechanisms of excitatory-inhibitory homeostasis regulate both the
mean activity and the distance to a bifurcation in a Wilson-Cowan cortical
node. Their model is
\begin{subequations}
\label{eq:pascoa_wc}
\begin{align}
    \tau_E\dot x_E
    &=
    -x_E+
    F_E\!\left(
        G_Ec_{EE}x_E-c_{EI}x_I+G_EI^{\rm ext}
    \right),\\
    \tau_I\dot x_I
    &=
    -x_I+
    F_I\!\left(c_{IE}x_E\right),
\end{align}
\end{subequations}
where \(F_E\) and \(F_I\) are logistic input-output functions, \(F_X(s)=[1+\exp(-(s-\mu_X)/\sigma_X)]^{-1}\), \(X\in\{E,I\}\), and \(G_E\) is a homeostatically regulated gain applied to excitatory input. The authors derive parameter values that impose a prescribed excitatory equilibrium $x_E^\star=\rho$, and use local bifurcation analysis to distinguish stable nodes, damped oscillatory responses, and sustained oscillations.

This model can be represented exactly in the form~\eqref{eq:FR}. Define the timescale matrix  $D_\tau=\diag(\tau_E^{-1},\tau_I^{-1})$ and
\begin{equation}\label{eq:pascoa_mapping}
    W=D_\tau
    \begin{bmatrix}
        G_Ec_{EE} & -c_{EI}\\
        c_{IE} & 0
    \end{bmatrix},
    \qquad
    u=D_\tau
    \begin{bmatrix}
        G_EI^{\rm ext}\\0
    \end{bmatrix},
\end{equation}
and let \(d_i=(D_\tau)_{ii}\) and \(\Phi_i(z)=d_iF_i(z/d_i)\). Then~\eqref{eq:pascoa_wc} becomes
\begin{equation}
    \dot x=-D_\tau x+\Phi(Wx+u).
\end{equation}
For the parameters used in the numerical experiment,
$\sigma_E=\sigma_I=0.25$, and hence $\sup_z F_i'(z)=\frac{1}{4\sigma_i}=1$. The transformed activations therefore satisfy Assumption~\ref{as:activation}. The matrix entering the LDS condition is
\begin{equation}
    A=W-D_\tau.
    \label{eq:pascoa_A}
\end{equation}

For the Wilson-Cowan architecture in~\eqref{eq:pascoa_wc}, the off-diagonal terms of \(A^\top\Lambda+\Lambda A\) can be cancelled by choosing, as in~\cite[SI]{BS-RW-DA:25},
\begin{equation}
    \Lambda=
    \diag\left(
        \frac{\tau_E}{c_{EI}},\,\frac{\tau_I}{c_{IE}}
    \right).
    \label{eq:pascoa_certificate}
\end{equation}
Indeed,
\begin{equation}
    A^\top\Lambda+\Lambda A
    =
    2\diag\left(
        c_{EI}^{-1}(G_Ec_{EE}-1),\,
        -c_{IE}^{-1}
    \right).
    \label{eq:pascoa_exact_lds}
\end{equation}
The certificate is therefore strict exactly when
\begin{equation}
    G_Ec_{EE}<1.
    \label{eq:pascoa_lds_boundary}
\end{equation}
This gives an input-independent global stability region that can be overlaid
directly on the local bifurcation portrait computed in
\cite{PSF-VPF:25}. The transformed sigmoid activations satisfy
Assumption~\ref{as:activation}, so Theorem~\ref{th:FR_main} gives a unique
equilibrium that is GES on \(\R^2\) throughout this region.

Figure~\ref{fig:pascoa_lds} compares the two analyses over the plane formed by
the target excitatory rate $\rho$ and the external input $I^{\rm ext}$.
Panel~A displays the local spectral abscissa of the homeostatically imposed
equilibrium. The shaded region is certified globally by~\eqref{eq:pascoa_lds_boundary};
the dashed curve is its exact boundary, while the solid curve marks the local
Hopf boundary. The three marked parameter points illustrate complementary
regimes. Panels~B and~E show an LDS-certified case in which all sampled
trajectories converge and the FR Lyapunov function $V_\Phi$
decreases. Panels~C and~F show a damped stable spiral outside the LDS region:
the equilibrium is locally stable for the chosen input, but
$A_{EE}=\tau_E^{-1}(G_Ec_{EE}-1)>0$, so no diagonal Lyapunov certificate can exist.
Panels~D and~G show a parameter point beyond the Hopf boundary, where the equilibrium is unstable and the simulations display persistent oscillatory activity.} The comparison separates the input-independent global guarantee
provided by LDS from the less conservative, but equilibrium-dependent, local
bifurcation analysis.

\begin{remark} The LDS certificate provides a sufficient, but not necessary, condition for GAS and GES. In particular, linear FR networks are globally exponentially stable whenever $W-D$ is Hurwitz, a strictly larger class than $\mc{LDS}$. A representative example is the inhibition-stabilized excitatory--inhibitory network of Ozeki et al.~\cite{OH-FIM-SES:09}, whose equilibrium is GES although the system matrix is not LDS (indeed, it is not even totally Hurwitz). Stability is achieved through inhibitory feedback that stabilizes an unstable excitatory mode, illustrating that LDS characterizes a structured subclass of stable networks rather than all stable FR dynamics. \end{remark}

\section{Discussion}\label{sec:discussion}
{\color{black}
The main result provides an input-independent global asymptotic and exponential stability certificate for asymmetric FR networks. Under Assumption~\ref{as:activation}, LDS of \(W-D\) guarantees a unique equilibrium that is GES on all of \(\R^n\) for every constant input. The explored theory covers most popular activation functions, including identity, ReLU, softplus, clipped linear-threshold, and logistic-sigmoid activations. Initial states may lie outside the natural FR state space \(\X_\Phi\), and finite-time entry into that set is not required.

The GES proof relies on a family of auxiliary Lyapunov functions. The activation extension is selected using the initial radius, but a uniform trapping estimate ensures that its trajectory remains where the extension agrees with the original activation. The final exponential constants depend only on \(D,W,\Lambda\). This construction separates the domain of the original integral representation from the domain of the stability conclusion. The explicit constants provide a global guarantee; their conservatism should be distinguished from the convergence rates observed in individual networks.

For clipped LTNs, the parameter \(\tau\) admits a complementary geometric interpretation. Small \(\tau\) emphasizes affine dissipation followed by projection at the boundary of \(\X\), whereas large \(\tau\) emphasizes the switching geometry induced by saturation. The canonical \(\tau=1\) dynamics combine these mechanisms. The two limits are therefore useful not as approximations required by the main theorem, but as analytically transparent systems that explain the structure of the Lyapunov construction.

The neuroscience case studies illustrate both the reach and the conservatism of the certificate. For the threshold-linear cycle of Zang et al., LDS enlarges a published sufficient weak-coupling stability region. For the homeostatic Wilson--Cowan model, the global LDS boundary can be overlaid on the local bifurcation diagram, explicitly separating an input-independent global guarantee from less conservative equilibrium-dependent local stability.
}

\section{Conclusions}\label{sec:conclusions}
This work settles a question posed by Hu and Wang more than two decades ago~\cite{SH-JW:02} and conjectured anew in~\cite{BS-RW-DA:25,RW-BS-DA:26}: for firing-rate networks with componentwise firmly nonexpansive activations, Lyapunov diagonal stability of \(W-D\) alone guarantees a unique equilibrium that is globally exponentially stable on all of \(\R^n\), for every constant input. No commutativity between synaptic and dissipation matrices, no symmetry or reciprocity of excitatory-inhibitory couplings, and no exponential family of LMIs is required; a single diagonal LMI suffices. The exponential constants depend only on \(D\), \(W\), and the diagonal certificate, and are therefore uniform over inputs, activations, and initial states. Because the certificate is invariant under the population time constants, one LDS check certifies an entire family of circuits with arbitrary heterogeneous timescales, precisely the regime that commutativity-based results exclude.

The key enabler is an integral Lyapunov function with a Fenchel-Young gap structure, which remains valid for flat, saturating, and noninvertible activations, combined with an activation-extension and trapping argument that lifts the guarantee from the natural state space to all of \(\R^n\). The \(\tau\)-LTN family makes the mechanism transparent: its fast limit isolates constrained linear dissipation, its slow limit isolates saturation-induced switching, and both inherit global exponential stability from the same LDS condition. In neuroscience models, the certificate is not merely sufficient on paper: it doubles the published stability region of a threshold-linear inhibitory cycle and reaches the exact boundary at which the full-support equilibrium loses stability, and it yields an input-independent global stability region for a homeostatic Wilson-Cowan node that can be read directly against its local bifurcation diagram.

LDS is not necessary for stability, as inhibition-stabilized networks demonstrate, and our results assume weakly-increasing activations and constant inputs. These limits point to the next steps: certificates that capture inhibition-stabilized regimes while retaining tractable global guarantees, sharper rates that exploit activation-specific slope information, and incremental and input-to-state stability under time-varying inputs, for which the input-uniform constants established here provide a natural starting point.

\appendices
\counterwithin{theorem}{section}
\renewcommand{\thetheorem}{A\thesection.\arabic{theorem}}

\section{Well-posedness}
\label{app:wellposed}
We prove the forward-invariance claim of Proposition~\ref{prop:FR_wellposed} for the general firing-rate network~\eqref{eq:FR}.
\begin{proof}[Proof of forward invariance in Proposition~\ref{prop:FR_wellposed}]
Write \(y_i=d_ix_i\) and \(\beta_i=(Wx+u)_i\). Variation of constants gives
\[y_i(t)=\mathrm e^{-d_it}y_i(0)
+d_i\int_0^t\mathrm e^{-d_i(t-s)}\phi_i(\beta_i(s))\,\de s.\]
For \(t>0\), the integral term is \((1-\mathrm e^{-d_it})\) times a weighted average of values in \(\mathcal I_i\). On the finite interval \([0,t]\), continuity makes these values a compact subset of \(\mathcal I_i\); hence their weighted average also belongs to \(\mathcal I_i\), including when its endpoints are open. The displayed expression is a convex combination of that average and \(y_i(0)\in\mathcal I_i\). Since \(\mathcal I_i\) is an interval, \(y_i(t)\in\mathcal I_i\). This holds for every \(i\) and every finite \(t\ge0\), so \(\X_\Phi\) is forward invariant.
\end{proof}

\section{Proof of Remark~\ref{rem:strict_comp}}
\label{app:strict_comp}
The decay~\eqref{eq:slowLyapunov-decay} transfers to the state once \(V_\infty\) is comparable to \(\|x-x^\star\|\) from both sides on \(\X\). The upper bound holds because \(V_\infty\) is Lipschitz on \(\X\) and vanishes at \(x^\star\). The lower bound requires strict complementarity, although the rate itself may not.

Near \(x^\star\), \(V_\infty\) is a sum of terms linear in the error plus a quadratic remainder, as in the proof of Theorem~\ref{thm:slow_GES}. Under strict complementarity, each saturated coordinate contributes a positive multiple of \(|x_i-x_i^\star|\), proportional to \(|(Ax^\star+u)_i|\), and each interior coordinate contributes a positive multiple of \(|(A(x-x^\star))_i|\). These terms vanish only if the error is zero on the saturated coordinates and lies in the kernel of the interior principal block of \(A\), which is LDS and hence invertible. They therefore bound \(\|x-x^\star\|\) from below near \(x^\star\), and compactness of \(\X\) with positive definiteness of \(V_\infty\) extends this bound to all of \(\X\). The rate \(d_{\min}\) then follows from~\eqref{eq:slowLyapunov-decay}.

Without strict complementarity, there is a feasible direction along which \(V_\infty\) grows only quadratically, which is why Theorem~\ref{thm:slow_GES} certifies \(d_{\min}/2\) in general.\hfill\(\square\)

\smallskip
\bibliographystyle{IEEEtran}%
\bibliography{ref, SB-main}

\end{document}